\pdfoutput=1
\documentclass{article}

\usepackage{microtype}
\usepackage{graphicx}
\usepackage{subcaption}
\usepackage{booktabs}

\usepackage{hyperref}
\hypersetup{colorlinks=true,linkcolor=blue!60!black,citecolor=blue!60!black,urlcolor=blue!60!black}

\usepackage{placeins}
\usepackage{algorithm}
\usepackage{algorithmic}

\usepackage{iclr2027_conference,times}
\usepackage{inconsolata}
\usepackage{xcolor}
\renewcommand{\cite}{\citep}
\iclrfinalcopy

\usepackage{amsmath}
\usepackage{amssymb}
\usepackage{mathtools}
\usepackage{amsthm}

\newcommand{\R}{\mathbb{R}}
\newcommand{\E}{\mathbb{E}}
\newcommand{\eps}{\varepsilon}
\newcommand{\calD}{\mathcal{D}}
\newcommand{\OPT}{\mathrm{OPT}}
\newcommand{\bA}{\mathbf{A}}
\newcommand{\bX}{\mathbf{X}}
\DeclareMathOperator{\Rec}{Rec}
\DeclareMathOperator{\Cost}{Cost}
\DeclareMathOperator{\cov}{cov}

\usepackage{xspace}
\newcommand{\qaivf}{QA-IVF\xspace}
\newcommand{\qascann}{QA-ScaNN\xspace}

\usepackage[skins]{tcolorbox}
\definecolor{goalbluefill}{RGB}{233,240,250}
\definecolor{goalbluebar}{RGB}{80,115,175}
\tcbset{blue tint/.style={colback=goalbluefill, colframe=goalbluebar}}
\newtcolorbox{goalbox}[1][]{%
  enhanced, sharp corners, frame hidden, boxrule=0pt,
  colback=black!5, colframe=black!50,
  borderline west={1.5pt}{0pt}{tcbcolframe},
  left=6pt, right=6pt, top=4pt, bottom=4pt,
  before skip=8pt, after skip=8pt, #1}

\usepackage[capitalize,noabbrev]{cleveref}

\theoremstyle{plain}
\newtheorem{theorem}{Theorem}[section]
\newtheorem{corollary}[theorem]{Corollary}
\theoremstyle{definition}
\newtheorem{definition}[theorem]{Definition}

\title{\fontsize{15}{18}\selectfont Learning Where to Store: Query-Aware Replication\\for Partition-Based Nearest Neighbor Search}

\author{Zachary Ives \quad Jiaming Liang \quad Ashwin Padaki\thanks{Corresponding authors: \texttt{\{apadaki,tianzh\}@engineering.upenn.edu}.} \quad Erik Waingarten \quad Tian Zhang\footnotemark[1] \\
University of Pennsylvania}

\begin{document}

\maketitle
{\renewcommand{\thefootnote}{}\footnotetext{This is the extended version of a paper that will appear at ICLR 2027.}}
\lhead{Preprint}

\begin{abstract}
  Approximate nearest neighbor (ANN) search is a core primitive in AI systems. Partition-based ANN indexes such as IVF and ScaNN group vectors into lists and perform cache-friendly scans of selected lists at query time. Improving the recall of these indexes typically requires scanning more lists, which directly increases query latency. We propose an alternative approach that replicates vectors across multiple lists. Specifically, we introduce \emph{query-aware replication}, which uses a sample of queries to learn where to place these copies. We formulate the allocation as a maximum coverage problem and solve it efficiently with a greedy algorithm. Across 24 datasets from the VIBE benchmark, query-aware replication increases the throughput of IVF at $90$\% recall by a median of $1.3\times$ (up to $11.5\times$) over query-agnostic replication methods, even when capped at $2\times$ the memory of a standard index. Combined with ScaNN, query-aware replication is the fastest CPU method in VIBE on two of its out-of-distribution datasets, even outperforming graph-based indexes.
\end{abstract}

\section{Introduction}
Over the past decade, \emph{approximate nearest neighbor} (ANN) search has emerged as a core primitive in AI systems. Documents, images, code, and user interactions are typically represented as high-dimensional vectors that capture semantic relationships, and ANN search enables fast retrieval over these representations. Specifically, given a dataset of vectors in $\R^d$, the goal is to build an \emph{index} that quickly finds the (approximate) nearest neighbors of a given query vector.

Among the many algorithmic approaches to approximate nearest neighbor search~\cite{aumuller20, jaasaari26}, \emph{partition-based indexes} such as IVF~\cite{jegou11} and ScaNN~\cite{guo20} are particularly simple and effective.\footnote{Partition-based indexes are used in billion-scale production systems including Pinecone~\cite{pinecone26}, turbopuffer~\cite{vanbenschoten26}, and Databricks~\cite{qu26}.} These indexes partition the dataset into inverted lists (e.g., using $k$-means in IVF) and answer queries by scanning a selected subset of lists (e.g., those whose centroids are closest to the query). Partition-based indexes offer several practical advantages over graph-based indexes such as HNSW~\cite{malkov20} and DiskANN~\cite{subramanya19}: scans are contiguous, enabling streaming reads rather than pointer chasing; the same index layout can be served from RAM, disk, or GPUs; updates require only simple list insertions and deletions; and filtered search is naturally supported.

Despite these advantages, achieving high recall at low query latency in partition-based indexes remains challenging. A query finds its true nearest neighbor only if the list containing that neighbor is scanned, so the standard approach to increasing recall is to increase the number of scanned lists. However, every query then pays the cost of scanning all lists, regardless of whether it needed the extra lists. Furthermore, in high dimensions, query-neighbor pairs straddle cluster boundaries, so finding all neighbors degrades to a linear scan (the \emph{curse of dimensionality}~\cite{andoni18}).

\begin{figure}[t]
  \centering
  \includegraphics[width=0.6\textwidth]{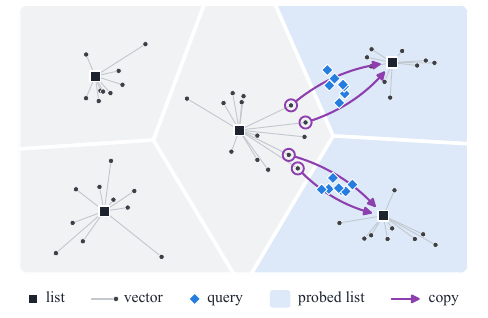}
  \caption{Query-aware replication in an IVF index. Each vector is stored in its nearest list, each query scans its nearest list (shaded in blue), and vectors are copied where queries need them (purple).}
  \label{fig:diagram}
\end{figure}

A natural alternative to scanning more lists is to \emph{replicate} dataset vectors across multiple lists, which improves query latency at the cost of a larger index. A simple idea is to copy each vector to its $r$ closest lists, but prior work has also explored other heuristics: SPANN~\cite{chen21} stores a vector in every list whose centroid is a $(1+\eps)$-approximate closest centroid, while SOAR~\cite{sun23} stores each vector in a single additional list, chosen so that the vector's offset from the new centroid is nearly orthogonal to its offset from its original centroid. Since these placement strategies are \emph{query-agnostic}, depending solely on the dataset geometry, they suffer from two key limitations:
\begin{enumerate}
  \item \textbf{Wasted replication:} A query-agnostic method may duplicate vectors that are rarely or never retrieved. This increases the index size without improving recall and slows down other queries that scan those lists.
  \item \textbf{Out-of-distribution queries:} More fundamentally, query-agnostic methods fail when queries are ``out-of-distribution'' relative to the dataset~\cite{jaasaari26}, as in cross-modal (e.g., text-to-image) retrieval~\cite{chen24} and attention~\cite{liu25}. In these settings, a query may route to clusters whose centroids are not among the closest centroids to its nearest neighbors.
\end{enumerate}

\paragraph{Our approach.} In this work, we design a \emph{query-aware} method for dataset placement. Our method applies to any partition-based index in which the lists a query scans are determined by a fixed routing rule (e.g., in IVF, the $\ell$ closest centroids). Given a sample of queries, we compute ground-truth query-neighbor pairs $(q,p)$ and the lists each query scans. The cost of a query $q$ is the sum of the sizes of its scanned lists, and a neighbor $p$ is found whenever it is placed in at least one of them, leading to the following problem:

\begin{goalbox}[blue tint]
  \textbf{Goal:} find the allocation of dataset vectors to lists that maximizes recall on the sampled query-neighbor pairs, subject to a budget on the average query cost.
\end{goalbox}

We show that the above allocation problem can be modeled exactly as \emph{budgeted maximum coverage}~\cite{khuller99} and solve it with a greedy algorithm. Our theoretical approach of learning an allocation from query samples falls within the data-driven algorithm design paradigm of~\citet{gupta20}, as does~\citet{khanna26} in the context of nearest neighbor search.

\paragraph{Theoretical results.} We give a simple greedy replication algorithm achieving a $(1-1/e)$-approximation to the optimal allocation, building on classical guarantees for maximum coverage~\cite{nemhauser78, khuller99}. Here, the worst-case approximation is in terms of recall: starting from any base index, our allocation obtains at least a $(1-1/e)$-fraction of the maximum recall gain achievable by any allocation under the average query cost budget. Finally, we provide generalization bounds guaranteeing that the recall and average query cost on the underlying distribution (i.e., on unseen queries from the same distribution) match the sample values when the number of query samples is moderately large. For instance, with $m$ lists of roughly equal size and each query scanning $\ell$ of them, the cost is within a $(1+\eps)$ factor of its sampled value if the number of samples is $\tilde{O}\big(m/(\ell\eps^2)\big)$; the recall is within $\eps$ of its sampled value if the number of samples is $\tilde{O}(b/\eps^2)$, where $b$ is the total number of copies.

\paragraph{Empirical results.} We apply query-aware replication to IVF~\cite{jegou11}, which we call \qaivf, and evaluate it on 24 datasets from VIBE~\cite{jaasaari26}. We compare it with vanilla IVF, query-agnostic replication (SPANN, SOAR, RAIRS~\cite{yang26}), and a query-aware baseline that stores popular nearest neighbors of sample queries in a shared list. At recall@$100\ge 0.9$, \qaivf achieves a median of $1.30\times$ (up to $11.5\times$ on llama) higher QPS than the fastest query-agnostic baseline, even with its index size capped at $2\times$ that of a standard IVF index. Against the query-aware baseline, the median QPS speedup is $1.27\times$ (up to $1.8\times$). By solving a linear programming relaxation, which upper bounds the optimum, we certify that on every dataset the greedy allocation achieves more than $96\%$ of the optimal coverage, far above the worst-case $1-1/e$. Finally, we show that the performance of \qaivf on the sample queries generalizes to the distribution: training and test candidate scans are within $2\%$ on every dataset, and the recall gap at index size 1.5$\times$ is at most $0.06$ on all but one dataset.

\paragraph{Public benchmark results.} We also implement query-aware replication on top of ScaNN~\cite{guo20}. On a public run of the VIBE benchmark~\cite{vibe26}, the resulting \qascann is the fastest of over 20 CPU methods, including graph-based indexes, on two of its 8 out-of-distribution datasets. On the other six, it reaches $19$--$55\%$ of the fastest method's throughput at recall@$100 \ge 0.9$, and averaged over all eight, it ranks third of 28 CPU methods, only behind two graph-based indexes.

\paragraph{Related work.} Prior replication methods for partition-based ANN indexes, including SPANN~\cite{chen21}, SOAR~\cite{sun23}, and RAIRS~\cite{yang26}, are query-agnostic. Query samples have been used to learn cluster rankings~\cite{vecchiato24,olausson26} and early-stopping rules~\cite{li20} for these indexes. Cluster with Auctions~\cite{bessa26} jointly learns a balanced partition of the dataset and a neural function that chooses which lists a query probes, optimized for the query distribution. LIRA~\cite{zeng25} trains a neural network to predict which lists contain the query's nearest neighbors; LIRA uses this model both to route queries and to place copies, whereas we fix the routing and learn the allocation from queries. In~\cref{app:lira}, we show that combining LIRA's router with query-aware replication scans fewer candidates than LIRA on every dataset.

Query samples have also been used in graph-based indexes. OOD-DiskANN~\cite{jaiswal22} inserts a sample of queries into the graph during construction, linking each to its nearest dataset vectors, and then deletes them. RoarGraph~\cite{chen24} connects each sample query's neighborhood with direct edges.

\paragraph{Organization of the paper.} In \Cref{sec:setup} we formally define the query-aware replication problem, and in \cref{sec:algorithm} we show that it is an instance of budgeted maximum coverage and give a greedy approximation algorithm along with generalization guarantees. In \Cref{sec:experiments}, we evaluate \qaivf on 24 VIBE datasets, and in \cref{sec:exp-vibe} we present public benchmark results for \qascann. The appendix contains the proofs and additional experiments.

\section{Problem Setup}\label{sec:setup}

Let $P\subset\R^d$ be a dataset of $n$ vectors. A \emph{partition-based index} consists of $m$ lists, indexed by $[m]$, and a \emph{routing function} $R$ that maps each query $q \in \R^d$ to the set $R(q)\subseteq [m]$ of lists it scans; we write $\ell = \max_q |R(q)|$ for the most lists any query scans.  For example, IVF computes centroids $c_1,\ldots,c_m$ via $k$-means clustering and sets $R(q)$ to the $\ell$ lists whose centroids are closest to $q$. Throughout, we assume that $R$ is fixed. \Cref{tab:notation} summarizes our notation.

\begin{table}[t]
  \caption{Notation used in Sections~\ref{sec:setup} and~\ref{sec:algorithm}.}
  \label{tab:notation}
  \begin{center}
    \begin{small}
      \setlength{\tabcolsep}{4pt}
      \begin{tabular}{@{}ll@{}}
        \toprule
        Symbol & Meaning \\
        \midrule
        $Q$ & sample of $s$ queries drawn from $\calD$ \\
        $R(q)$ & lists that query $q$ scans \\
        $A(p)$ & lists that store vector $p$ \\
        $N_k(q)$ & $q$'s $k$ nearest neighbors \\
        $F_A(q)$ & neighbors in $N_k(q)$ that $q$ finds under $A$ \\
        $c_A(q)$ & vectors $q$ scans under $A$ \\
        $\cov(X)$ & demand pairs covered by copies $X$ \\
        $\hat\pi_j$ & fraction of $Q$ that scans list $j$ \\
        $c(p,j)$ & cost of copy $(p,j)$, equal to $\hat\pi_j$ \\
        \bottomrule
      \end{tabular}
    \end{small}
  \end{center}
  \vskip -0.1in
\end{table}

A \emph{dataset allocation} $A$ assigns each vector $p \in P$ to a set of lists $A(p) \subseteq [m]$, so that list $j$ stores $L_j(A) = \{p \in P : j \in A(p)\}$.\footnote{Each list stores its own copy of every vector in it, as opposed to a pointer, so that list scans are contiguous. Therefore, an allocation $A$ incurs space proportional to $|A| = \sum_p |A(p)|$.}\label{fn:copies} A standard index has $|A(p)| = 1$ for every $p$. A query $q$ scans every vector stored in its routed lists, so its cost is $c_A(q) = \sum_{j\in R(q)} |L_j(A)|$, and it finds a vector $p$ whenever $A(p)\cap R(q)\ne \emptyset$.

We assume queries are drawn from an unknown distribution $\calD$ over $\R^d$. For a query $q$, let $N_k(q)\subseteq P$ denote its $k$ nearest neighbors in $P$, and let $F_A(q) = \{p\in N_k(q) : A(p)\cap R(q) \ne \emptyset\}$ be those that $q$ finds under $A$. The \emph{recall}\footnote{When scanned vectors are scored exactly, $\Rec_{\calD}$ is precisely recall@$k$. With approximate scoring (e.g., quantized distances in ScaNN), it is an upper bound on recall@$k$.} and \emph{expected cost} of $A$ are
\begin{align*}
  \Rec_{\calD}(A) &= \E_{q \sim \calD}\big[\,|F_A(q)|/k\,\big], \\
  \Cost_{\calD}(A) &= \E_{q \sim \calD}\big[\,c_A(q)\,\big].
\end{align*}
Given a sample $Q = \{q_1, \dots, q_s\}$ of queries drawn i.i.d.\ from $\calD$, we write $\Rec_Q(A)$ and $\Cost_Q(A)$ for the corresponding averages over $Q$.

Optionally, we fix a \emph{base allocation} $A_0$ and only add copies to it. That is, we optimize over allocations $A \supseteq A_0$, meaning $A(p) \supseteq A_0(p)$ for every $p \in P$. This provides a robustness guarantee that recall never falls below that of the base index on any query. Formally, given a cost budget $B$, our goal is to solve the following optimization problem:
\begin{goalbox}[bottom=2pt]
  \refstepcounter{equation}\label{eq:qar}%
  \hfill$\displaystyle \max_{A \supseteq A_0} \ \Rec_Q(A) \quad \text{subject to} \quad \Cost_Q(A) \le B.$\hfill(\theequation)
\end{goalbox}

\section{Query-Aware Replication Algorithm}\label{sec:algorithm}

In this section, we demonstrate that \eqref{eq:qar} is an instance of \emph{budgeted maximum coverage}~\cite{khuller99}. We give a greedy algorithm achieving a $(1-1/e)$-factor approximation to the optimal allocation (Subsection~\ref{sec:greedy}). Finally, we provide generalization bounds on how much the recall and cost of the resulting allocation under $\calD$ can differ from their sample values (Subsection~\ref{sec:generalization}).

\subsection{Reduction to Budgeted Maximum Coverage}\label{sec:reduction}

For an allocation $A$, it will be convenient to refer to its set of \emph{copies} $A\subseteq P \times [m]$, where $(p,j)\in A$ denotes that $p$ is stored in list $j$. For $A\supseteq A_0$, we will write $X := A\setminus A_0$.

\begin{definition}[Demand pair and coverage]
  For $q\in Q$ and $p\in N_k(q)$, we call $(q,p)$ a \emph{demand pair} if $A_0(p)\cap R(q) = \emptyset$. We say that $(p,j)$ \emph{covers} $(q,p)$ if $j\in R(q)$, and we write $\cov(X)$ for the demand pairs covered by a copy $(p,j)\in X$.
\end{definition}

Let $\hat\pi_j = |\{q\in Q : j\in R(q)\}| / s$ denote the fraction of queries that scan list $j$. The marginal cost of adding a copy $(p,j)$ is $c(p,j) := \hat\pi_j$. We let $c(X) = \sum_{(p,j)\in X} c(p,j)$. Therefore: \begin{align*}
  \Rec_{Q}(A) &= \Rec_Q(A_0) + |\cov(X)| / (sk), \\
  \Cost_Q(A) &= \Cost_Q(A_0) + c(X).
\end{align*}

Hence,~\eqref{eq:qar} is equivalent to \begin{equation}\label{eq:bmc}
  \max_{X} \ |\cov(X)| \quad \text{subject to} \quad c(X) \le B',
\end{equation} with $B' = B - \Cost_Q(A_0)$. This is precisely an instance of budgeted maximum coverage~\cite{khuller99} where the elements are the demand pairs, the sets are the copies, and the cost of a copy $(p,j)$ is $c(p,j) = \hat\pi_j$.

\subsection{The Greedy Algorithm}\label{sec:greedy}

We solve~\eqref{eq:bmc} with a \emph{greedy replication} algorithm (Algorithm~\ref{alg:greedy}) that repeatedly adds the copy that covers the most uncovered demand pairs per unit cost, that is, the copy $(p,j) \in P \times [m]$ maximizing
\[
  \alpha(p,j) := \frac{|\cov(X\cup\{(p,j)\})| - |\cov(X)|}{c(p,j)}.
\]

\begin{algorithm}[t]
  \caption{Greedy replication}
  \label{alg:greedy}
  \begin{algorithmic}[1]
    \STATE {\bfseries Input:} demand pairs, copy costs $c(p,j)$, budget $B'$
    \STATE $X \gets \emptyset$
    \WHILE{$c(X) < B'$ and $\max_{(p,j)} \alpha(p,j) > 0$}
      \STATE $(p,j) \gets \arg\max_{(p,j)} \alpha(p,j)$
      \STATE $X \gets X \cup \{(p,j)\}$
    \ENDWHILE
    \STATE {\bfseries return} $\bX = X$
  \end{algorithmic}
\end{algorithm}

The standard analysis of the greedy algorithm for budgeted maximum coverage shows that greedy replication yields a $(1-1/e)\approx 0.632$-approximation to the optimal allocation.

\begin{theorem}[\citealp{khuller99}]\label{thm:main}
  Let $\OPT(B')$ be the optimum of~\eqref{eq:bmc} and let $\mathbf{X}$ be the output of Algorithm~\ref{alg:greedy}. Then, \[|\cov(\bX)| \ge (1-1/e)\cdot \OPT(B'),\] and $c(\bX) < B' + 1$.
\end{theorem}

For completeness, we include a proof of Theorem~\ref{thm:main} in Appendix~\ref{app:proofs}. This directly implies the following guarantee for the original problem~\eqref{eq:qar}.

\begin{corollary}\label{cor:main}
  Let $\bA = A_0 \cup \bX$. Then, $\Cost_Q(\bA) < B+1$, and for any other allocation $A\supseteq A_0$ with $\Cost_Q(A)\le B$, \[\frac{\Rec_Q(\bA) - \Rec_Q(A_0)}{\Rec_Q(A) - \Rec_Q(A_0)}\ge 1-1/e.\]
\end{corollary}

\paragraph{Time and space complexity.} We can efficiently implement Algorithm~\ref{alg:greedy} as follows. For each demand pair $(q,p)$, store the list of copies $(p,j)$ covering it. And for each $(p,j)$, store the list of demand pairs $(q,p)$ it covers. This takes space $O(sk\ell)$, in addition to the $|\bA|$ entries of the index itself (see footnote~\ref{fn:copies}).

Then, maintain a max-heap on the copies $(p,j)\in P\times[m]$ that cover at least one demand pair, where the key of $(p,j)$ is $\alpha(p,j)$. At each step, pop the maximum $\alpha(p,j)$ from the heap in time $O(\log(sk\ell))$. To update the heap, for each newly covered $(q,p)$, find all $(p',j')$ covering it and decrement the numerator of $\alpha(p',j')$. Each of the $sk$ pairs is covered at most once, so at most $sk\ell$ decrements occur and the runtime is $O(sk\ell\log(sk\ell))$.

This does not include computing the learning queries' $k$ nearest neighbors, which takes $O(snd)$ time by brute force.\footnote{\label{fn:knn}In practice, this step can be made cheaper by logging queries as they are served or using an ANN index instead of brute force.}

\paragraph{Approximation certificate.} We can write an LP relaxation of~\eqref{eq:bmc} using continuous variables $z_{(p,j)}\in[0,1]$ for each copy $(p,j)$ and $y_{(q,p)}\in[0,1]$ for each demand pair $(q,p)$, maximizing $\sum_{(q,p)} y_{(q,p)}$ subject to $y_{(q,p)} \le \sum_{(p,j)\text{ covers } (q,p)} z_{(p,j)}$ and $\sum_{(p,j)} c(p,j) z_{(p,j)} \le B'$. The optimum of this LP is an upper bound on $\OPT(B')$. In Appendix~\ref{app:lp} we solve this LP on real instances, demonstrating that the observed approximation ratio is above $0.96$.

\begin{figure*}[t]
  \centering
  \includegraphics[width=\textwidth]{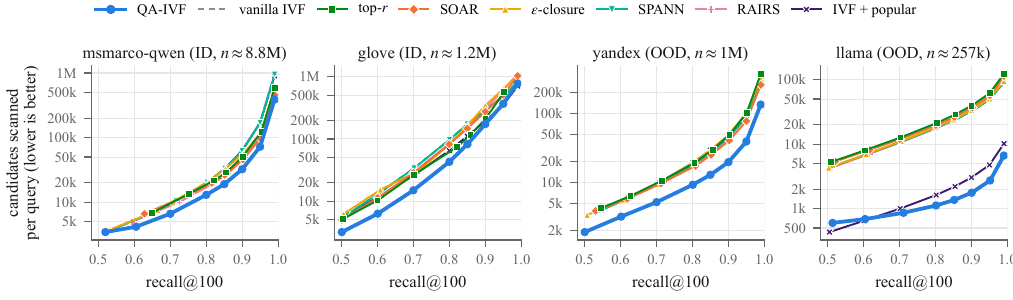}
  \caption{Recall@100 against candidates scanned per query with no cap on index size, on two ID and two OOD datasets. Each point is a method's cheapest configuration at a recall target. Lower is better: the vertical gap between \qaivf (blue) and the lowest baseline at a given recall is its reduction in candidates scanned. The corresponding figures for all datasets are in \cref{app:full-curves}.}
  \label{fig:recall-cand}
\end{figure*}

\begin{table*}[t]
  \caption{Baseline allocation rules and parameter settings. Here, $x$ denotes a base vector, $c$ its home centroid (i.e., its nearest one), and $c'$ another centroid; we use the notation $\gamma = x - c$ and $\gamma' = x - c'$.}
  \label{tab:baselines}
  \begin{center}
    \begin{small}
      \begin{tabular}{lp{5.3cm}l}
        \toprule
        Method & Rule & Settings \\
        \midrule
        Vanilla IVF~\cite{jegou11} & home list only & -- \\
        top-$r$ & the $r$ closest lists & $r \in \{2,4,8,16,32\}$ \\
        SOAR~\cite{sun23} & home list plus the $c'$ minimizing $\|\gamma'\|^2 + \lambda \langle \gamma, \gamma'\rangle^2 / \|\gamma\|^2$ & $\lambda \in \{0.5, 1, 1.5, 2\}$ \\
        $\eps$-closure~\cite{chen21} & every $c'$ (of the 64 closest) with $\|\gamma'\| \leq (1+\eps)\|\gamma\|$, at most 8 copies & 9 values of $\eps \in [0.005, 10]$ \\
        SPANN~\cite{chen21} & $\eps$-closure, skipping $c'$ if a chosen $c''$ has $\|c' - c''\| \leq \|\gamma'\|$ & same $\eps$ \\
        RAIRS~\cite{yang26} & home list plus the $c'$ (of the 10 closest) minimizing $\|\gamma'\|^2 + \lambda\langle \gamma, \gamma'\rangle$ & $\lambda = 0.5$, default and strict \\
        IVF + popular & home list, except the $R$ vectors most often among the learning queries' neighbors, which are scanned by every query & $R \in [0, n]$ \\
        \bottomrule
      \end{tabular}
    \end{small}
  \end{center}
  \vskip -0.1in
\end{table*}

\subsection{Generalization Bounds}\label{sec:generalization}

Corollary~\ref{cor:main} guarantees that the greedy allocation $\bA$ has high recall and low cost with respect to the query samples $Q$. We now investigate how large $Q$ must be so that the recall and cost on $\calD$ are close to those on $Q$.

\begin{theorem}[Cost generalization]\label{thm:cost-gen}
  Let $L = \ln(m/\delta)$. With probability at least $1-\delta$ over $Q\sim\calD^{s}$, every allocation $A$ satisfies \[\Cost_\calD(A) \le \Cost_Q(A) + \sqrt{\frac{2L\,|A|\Cost_Q(A)}{s}} + \frac{4L\,|A|}{s},\] where $|A| = \sum_p |A(p)|$ is the number of stored entries.
\end{theorem}

In particular, $\Cost_\calD(A) \le (1+\eps)\Cost_Q(A)$ for $\eps \le 1$ once $s \ge 8L|A|/(\eps^2 \Cost_Q(A))$. When the lists are roughly balanced, $\Cost_Q(A) \approx \ell|A|/m$, so it suffices that $s \ge 8m\ln(m/\delta)/(\ell\eps^2)$.

\begin{theorem}[Recall generalization]\label{thm:recall-gen}
  Let $b_A = |A \setminus A_0|$ be the number of copies that $A$ adds to $A_0$, and $L_A = \ln(2/\delta) + b_A\ln(2nm)$. With probability at least $1-\delta$ over $Q\sim\calD^{s}$, every allocation $A\supseteq A_0$ satisfies \[\Rec_\calD(A) \ge \Rec_Q(A) - \sqrt{\frac{L_A}{2s}}.\]
\end{theorem}

In particular, $\Rec_{\calD}(A) \ge \Rec_Q(A) - \eps$ once $s\ge L_A/(2\eps^2)$. Unlike the cost bound, this grows with the number of copies rather than with the number of lists.

Both proofs are deferred to Appendix~\ref{app:proofs}.

\section{Empirical Evaluation}\label{sec:experiments}

In this section, we empirically evaluate the greedy replication (Algorithm~\ref{alg:greedy}) of Section~\ref{sec:algorithm}. We call IVF with query-aware replication \emph{\qaivf}. The main question we seek to answer is whether query-aware replication gives a better recall-latency tradeoff than query-agnostic replication (Section~\ref{sec:exp-main}). We find that it does on nearly every dataset, even when the query-aware index is limited to $2\times$ the size of a standard IVF index. We also measure the performance of the greedy allocation relative to the optimal allocation on empirical instances (Section~\ref{sec:exp-lp}) and how well recall and cost on the sample queries generalize to the unseen test queries (Section~\ref{sec:exp-gen}).

\subsection{Experimental Setup}\label{sec:exp-setup}

\paragraph{Datasets.} We evaluate various replication methods on 24 datasets of the VIBE benchmark~\cite{jaasaari26}. 15 of these datasets have \emph{in-distribution} (ID) queries and the other 9 have \emph{out-of-distribution} (OOD) queries (e.g., as in cross-modal, attention, or multi-vector retrieval). The number of base vectors ranges from $188$k to $21$M and the dimensionality ranges from $128$ to $5120$ (see Table~\ref{tab:datasets}).

Each dataset comes with a test set of $1000$ queries with their exact $100$ nearest neighbors. The OOD datasets also come with a sample of learning queries $Q$. For the ID datasets, we set $Q$ to be a random sample of 20\% of the base vectors and compute their $100$ nearest neighbors in the dataset, excluding the vector itself. All datasets use the $L_2$ distance metric except for llama, yi, and the two cqadupstack datasets, which use maximum inner product.

\begin{figure*}[t]
  \centering
  \includegraphics[width=\textwidth]{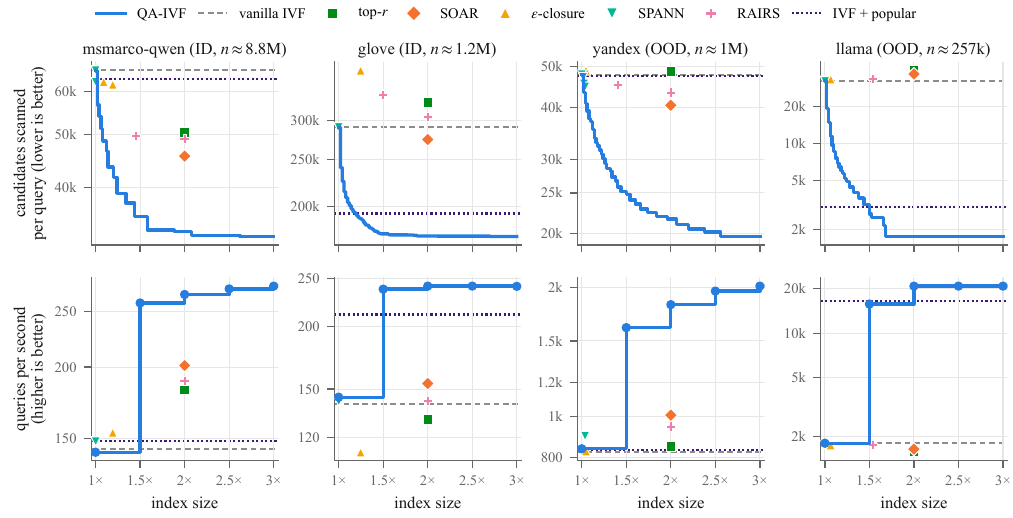}
  \caption{Index size against query cost at recall@100 $\geq 0.9$. The top row measures candidates scanned per query, and the bottom row shows QPS. The dashed line is the cost of vanilla IVF, and the dotted line that of IVF + popular. The corresponding figures for all datasets are in \cref{app:full-size}.}
  \label{fig:size-cost}
\end{figure*}

\begin{table*}[!t]
  \caption{Multiplicative QPS speedup of \qaivf at capped index size, over the fastest query-agnostic method (``Baseline'' column), at recall@100 $\geq 0.9$. When IVF + popular (``Pop.'') is faster than this baseline, the row below gives the speedup over it. The table for candidate scans is in \cref{app:full-size}.}
  \label{tab:speedup-qps}
  \begin{center}
    \begin{small}
      \setlength{\tabcolsep}{3pt}
      \begin{tabular}[t]{llcccc}
        \toprule
        \multicolumn{2}{l}{\textit{In-distribution queries}} & \multicolumn{4}{c}{\qaivf, index size} \\
        \cmidrule(lr){3-6}
        Dataset & Baseline & $\leq 1.5\times$ & $\leq 2\times$ & $\leq 2.5\times$ & $\leq 3\times$ \\
        \midrule
        celeba-resnet & SOAR & 1.29 & 1.38 & 1.44 & 1.44 \\
        simplewiki-openai & SOAR & 1.11 & 1.15 & 1.15 & 1.15 \\
        ccnews-nomic & SOAR & 1.29 & 1.41 & 1.38 & 1.38 \\
        inaturalist-resnet & RAIRS & 1.19 & 1.21 & 1.21 & 1.21 \\
        yahoo-minilm & SOAR & 1.03 & 1.08 & 1.09 & 1.09 \\
        landmark-dino & SOAR & 1.32 & 1.33 & 1.37 & 1.37 \\
        landmark-nomic & SPANN & 1.26 & 1.26 & 1.26 & 1.26 \\
        agnews-mxbai & RAIRS & 1.25 & 1.29 & 1.29 & 1.29 \\
        glove & SOAR & 1.55 & 1.57 & 1.57 & 1.57 \\
        \quad vs.\ Pop. &  & 1.12 & 1.14 & 1.14 & 1.14 \\
        imagenet-clip & RAIRS & 1.30 & 1.30 & 1.30 & 1.30 \\
        arxiv-nomic & RAIRS & 1.28 & 1.27 & 1.29 & 1.29 \\
        codesearchnet-jina & SOAR & 1.03 & 1.13 & 1.17 & 1.17 \\
        gooaq-distilroberta & SOAR & 1.11 & 1.27 & 1.27 & 1.27 \\
        msmarco-qwen & SOAR & 1.29 & 1.33 & 1.36 & 1.38 \\
        dpr-jina & RAIRS & 1.25 & 1.36 & 1.36 & 1.36 \\
        \bottomrule
      \end{tabular}\hspace{1em}%
      \begin{tabular}[t]{llcccc}
        \toprule
        \multicolumn{2}{l}{\textit{Out-of-distribution queries}} & \multicolumn{4}{c}{\qaivf, index size} \\
        \cmidrule(lr){3-6}
        Dataset & Baseline & $\leq 1.5\times$ & $\leq 2\times$ & $\leq 2.5\times$ & $\leq 3\times$ \\
        \midrule
        yi & $\eps$-cl. & 3.57 & 4.58 & 4.98 & 5.27 \\
        \quad vs.\ Pop. &  & 0.91 & 1.17 & 1.27 & 1.35 \\
        llama & IVF & 8.69 & 11.50 & 11.50 & 11.50 \\
        \quad vs.\ Pop. &  & 0.96 & 1.27 & 1.27 & 1.27 \\
        coco-nomic & IVF & 1.01 & 1.21 & 1.27 & 1.32 \\
        cqadupstack-lemur & SOAR & 0.97 & 1.06 & 1.20 & 1.40 \\
        cqadupstack-muvera & SOAR & 1.15 & 1.31 & 1.46 & 1.58 \\
        yandex & SOAR & 1.60 & 1.81 & 1.95 & 2.01 \\
        laion-clip & IVF & 1.00 & 1.00 & 1.00 & 1.00 \\
        imagenet-align & IVF & 1.02 & 1.02 & 1.02 & 1.02 \\
        \quad vs.\ Pop. &  & 0.99 & 0.99 & 0.99 & 0.99 \\
        hotpotqa-harrier & SOAR & 1.38 & 1.38 & 1.38 & 1.38 \\
        \midrule
        Median & & \textbf{1.26} & \textbf{1.30} & \textbf{1.30} & \textbf{1.34} \\
        Median incl.\ Pop. & & \textbf{1.17} & \textbf{1.27} & \textbf{1.27} & \textbf{1.30} \\
        \bottomrule
      \end{tabular}
    \end{small}
  \end{center}
  \vskip -0.1in
\end{table*}

\paragraph{Index.} We build IVF indexes with $m = \lfloor\sqrt{n}\rfloor$ lists, with centroids computed via $k$-means on the base vectors. Every method uses the same centroids; they differ only in the allocation. We use the base allocation that stores each vector in its nearest centroid in $L_2$ distance. The routing function $R(q)$ is given by the $\ell$ closest centroids (by $L_2$ distance or inner product, depending on the dataset).

\paragraph{Baselines.} We compare against vanilla IVF~\cite{jegou11} and five query-agnostic replication rules: top-$r$, SOAR~\cite{sun23}, $\eps$-closure and SPANN~\cite{chen21}, and RAIRS~\cite{yang26}. \Cref{tab:baselines} gives each rule and the parameter settings we sweep over. We also compare against \emph{IVF + popular}, which uses the learning queries more directly: in addition to the standard IVF index, each query scans the $R$ base vectors that appear most often among the learning queries' nearest neighbors (\cref{app:popular}). This tests whether \qaivf's gains come only from a few vectors that are often among the queries' neighbors, rather than from where it places their copies.

\paragraph{\qaivf.} We use Algorithm~\ref{alg:greedy}, starting from the standard IVF base allocation and using the learning queries $Q$. We sweep the training probe count (which determines the set of demand pairs) over $\ell_{\text{train}} \in \{1,2,4\}$ and for each setting, we run the greedy procedure until every demand pair is covered. Since the greedy's allocations are nested, a single run gives an allocation at every intermediate index size; we evaluate sizes in steps of $0.02$ up to $3$ entries per vector and on a coarser grid beyond.

We sweep the query-time probe count $\ell = 1, 2, 3, \dots$ independently of $\ell_{\text{train}}$, stopping once recall@$100$ reaches $0.995$ or queries scan more than $n$ candidates on average. For each size cap and recall target, we report the configuration $(\ell_{\text{train}}, \text{size}, \ell)$ within the cap that reaches the target on the test queries with the fewest candidates scanned per query. For the query-agnostic baselines, we sweep over parameter settings and $\ell$ the same way.

\begin{table}[!t]
  \caption{Recall gap (training minus test recall) and candidate ratio (training $\div$ test candidates) of \qaivf at index sizes $1.5\times$ and $3\times$. Datasets are ordered by $s/n$, the number of learning queries per base vector; $(^\star)$ indicates out-of-distribution queries.}
  \label{tab:gen-main}
  \begin{center}
    \begin{small}
      \renewcommand{\arraystretch}{0.95}\setlength{\tabcolsep}{2.5pt}
      \begin{tabular}{lcccccc}
        \toprule
        & & & \multicolumn{2}{c}{Recall gap} & \multicolumn{2}{c}{Cand.\ ratio} \\
        \cmidrule(lr){4-5} \cmidrule(lr){6-7}
        Dataset & $s/n$ & $\ell_{\text{train}}$ & $1.5\times$ & $3\times$ & $1.5\times$ & $3\times$ \\
        \midrule
        cqadupstack-lemur$^\star$ & 2.91 & 4 & $0.002$ & $0.007$ & 0.98 & 0.99 \\
        cqadupstack-muvera$^\star$ & 2.91 & 4 & $0.008$ & $0.009$ & 1.00 & 1.00 \\
        yandex$^\star$ & 1.00 & 4 & $0.011$ & $0.029$ & 1.00 & 1.01 \\
        laion-clip$^\star$ & 1.00 & 1 & $0.007$ & $0.018$ & 1.00 & 1.00 \\
        llama$^\star$ & 1.00 & 1 & $0.002$ & $0.006$ & 1.00 & 1.01 \\
        yi$^\star$ & 0.99 & 4 & $0.017$ & $0.023$ & 0.99 & 0.99 \\
        coco-nomic$^\star$ & 0.40 & 4 & $0.024$ & $0.039$ & 1.02 & 1.01 \\
        imagenet-align$^\star$ & 0.25 & 1 & $0.013$ & $0.007$ & 1.00 & 1.00 \\
        celeba-resnet & 0.20 & 4 & $0.029$ & $0.089$ & 1.01 & 1.01 \\
        simplewiki-openai & 0.20 & 4 & $0.024$ & $0.085$ & 1.00 & 0.99 \\
        ccnews-nomic & 0.20 & 2 & $0.035$ & $0.092$ & 1.01 & 0.99 \\
        inaturalist-resnet & 0.20 & 2 & $0.042$ & $0.093$ & 1.00 & 1.00 \\
        yahoo-minilm & 0.20 & 4 & $0.059$ & $0.116$ & 1.01 & 0.99 \\
        landmark-dino & 0.20 & 2 & $0.039$ & $0.096$ & 1.01 & 1.00 \\
        landmark-nomic & 0.20 & 2 & $0.035$ & $0.079$ & 1.00 & 0.99 \\
        agnews-mxbai & 0.20 & 4 & $0.036$ & $0.084$ & 0.99 & 0.99 \\
        glove & 0.20 & 4 & $0.050$ & $0.140$ & 1.00 & 0.99 \\
        imagenet-clip & 0.20 & 2 & $0.032$ & $0.081$ & 0.99 & 1.00 \\
        arxiv-nomic & 0.20 & 2 & $0.045$ & $0.102$ & 0.99 & 1.00 \\
        codesearchnet-jina & 0.20 & 4 & $0.035$ & $0.098$ & 1.00 & 1.00 \\
        gooaq-distilroberta & 0.20 & 4 & $0.025$ & $0.082$ & 1.00 & 1.00 \\
        msmarco-qwen & 0.20 & 2 & $0.042$ & $0.102$ & 0.99 & 0.99 \\
        dpr-jina & 0.20 & 4 & $0.036$ & $0.097$ & 0.99 & 0.99 \\
        hotpotqa-harrier$^\star$ & 0.019 & 4 & $0.255$ & $0.295$ & 0.99 & 0.99 \\
        \bottomrule
      \end{tabular}
    \end{small}
  \end{center}
  \vskip -0.1in
\end{table}

\paragraph{Metrics and timing.} For each allocation, we report the following metrics: recall@100 on the test queries; the number of candidates scanned per query; single-threaded query latency (see Appendix~\ref{app:latency} for full details); and the average number of entries per vector, $\sum_p |A(p)|/n$, which is our measure of index size. Experiments run on an AMD EPYC 9575F machine ($2 \times 64$ cores) with 3~TB of RAM.

\subsection{Query-Aware vs. Query-Agnostic Replication}\label{sec:exp-main}

We compare \qaivf with the query-agnostic baselines first with no limit on index size (\cref{fig:recall-cand}) and then under a size cap (\cref{fig:size-cost,tab:speedup-qps}). With no size cap we report the number of candidate scans, which gives a hardware-independent measurement. We measure latency for selected size-capped configurations.

\paragraph{No size cap.} Figures~\ref{fig:recall-cand} and~\ref{fig:recall-cand-all} show that \qaivf is on or below every baseline's recall-candidates curve on most datasets and recall thresholds, with the widest gaps on OOD datasets such as yandex and llama: at recall $0.9$, \qaivf's curve lies about $2\times$ below every baseline's on yandex and $1.7\times$ below on llama. Across all 24 datasets, \qaivf scans a median of $1.37\times$ and $1.12\times$ fewer candidates than the best baseline at recall $0.9$ and $0.99$, respectively; at recall $0.9$, the ratio ranges from $1.08\times$ to $3.08\times$ on the $22$ datasets where \qaivf adds any copies (see per-dataset values in Table~\ref{tab:nocap}). On laion and imagenet-align, \qaivf adds no copies and matches the performance of standard IVF; on imagenet-align, IVF + popular scans $3\%$ fewer candidates.

\paragraph{Size cap.} Since the greedy's allocations are nested, we can evaluate \qaivf's performance at any size budget; in contrast, each baseline offers only a few sizes (e.g., $2\times$ for SOAR, near $1\times$ for SPANN). Figures~\ref{fig:size-cost} and~\ref{fig:size-cost-all} demonstrate that even with relatively few copies, \qaivf overtakes the baselines. When limited to $2\times$ the size of a standard index, \qaivf achieves a median of $1.30\times$ higher QPS (up to $11.5\times$ on llama) than the fastest query-agnostic method, even when baselines use up to $3\times$ the size. Against the fastest baseline including IVF + popular, the median speedup is $1.27\times$ (up to $1.81\times$ on yandex). When the index size of \qaivf is limited to $1.5\times$, the median speedups are $1.26\times$ (up to $8.7\times$ on llama) and $1.17\times$, respectively. \cref{app:full-size} reports the reductions in candidate scans, which are generally even larger for \qaivf, suggesting that the method may be more favorable for larger datasets. \Cref{tab:speedup-qps} gives the per-dataset QPS speedups.

\paragraph{Popular vectors on llama and yi.} On llama and yi, the nearest neighbors of most queries are concentrated within a relatively small set of vectors. On llama, IVF with the $2{,}633$ most popular vectors (about $1\%$ of the dataset) in a shared list scans $10.7\times$ fewer candidates than vanilla IVF at recall $0.9$, and on yi it scans $3.7\times$ fewer. On llama and yi, \qaivf with index size $\leq 2\times$ still scans $1.72\times$ and $1.39\times$ fewer candidates than it (\cref{app:popular}).

\paragraph{Learning-set centroids.} In \cref{app:centroids}, we test whether computing the IVF centroids from the learning queries rather than from the base vectors helps on OOD datasets. On the cross-modal datasets coco, imagenet-align, and laion, it does: if each method uses its better choice of centroids, \qaivf scans $4.7\times$, $4.9\times$, and $2.1\times$ fewer candidates than the best baseline at recall $0.9$, up from $1.3\times$, $1.0\times$, and $1.0\times$ with base-vector centroids. On the other OOD datasets, every method is slower with learning-set centroids. Since learning partitions is not the focus of this work, we leave a more thorough study to future work.

\paragraph{LIRA.} In~\cref{app:lira}, we compare against LIRA~\cite{zeng25}, which learns both a router and a replication rule. Combining its router with query-aware replication scans fewer candidates than LIRA on all 24 datasets, by a median of $1.23\times$ at recall $0.9$ and index size $\leq 1.5\times$.

\subsection{Near-Optimality of Greedy}\label{sec:exp-lp}

For each of the $22$ datasets where \qaivf adds copies, we compare its greedy allocation used in \cref{sec:exp-main} (recall $0.9$, size $\le 3\times$) against the LP relaxation of~\eqref{eq:bmc} at the same cost, which upper-bounds the coverage of any allocation (\cref{app:lp}). We find that the greedy allocation covers more than $96\%$ as many demand pairs as the LP upper bound on every dataset (median $98.8\%$), far above the $1-1/e\approx 63\%$ guaranteed by \cref{thm:main}. In overall training recall (as opposed to recall gain), the greedy allocation is within 1.5\% of the bound (see \cref{fig:lp}). We conclude that a better optimizer has very little to gain.

\subsection{Generalization Error}\label{sec:exp-gen}

\Cref{tab:gen-main} compares recall and candidate scans on the learning queries with those on the test queries, at $\ell = \ell_{\text{train}}$. Candidate scans generalize very well, with training and test candidate scans within 2\% on every dataset. This is consistent with \cref{thm:cost-gen}, which suggests that sample size should grow linearly with $m=\Theta(\sqrt{n})$ as opposed to $n$.

On the other hand, the gap in recall depends heavily on sample size and the number of copies: on ID datasets, the gap is between $0.02$ and $0.06$ at $1.5\times$ index size and between $0.08$ and $0.14$ at $3\times$ index size; on OOD datasets other than hotpotqa, the gap is consistently at most $0.04$, and on hotpotqa it is between $0.26$ and $0.30$. The results are consistent with \cref{thm:recall-gen}, which suggests that the sample size should grow linearly with the number of copies, and hence with $n$: $|Q|\approx 0.2n$ on ID datasets, as opposed to between $0.25n$ and $2.91n$ on OOD datasets other than hotpotqa, and only $0.019n$ on hotpotqa (\cref{tab:datasets}). Because the configurations in \cref{sec:exp-main} are selected on test recall, the speedups there already account for this gap; even on hotpotqa, \qaivf is $1.38\times$ faster than the best baseline.

\section{Query-Aware ScaNN on VIBE}\label{sec:exp-vibe}

Since query-aware replication applies to any partition-based index with a fixed routing rule, we also integrate it into ScaNN~\cite{guo20}. \emph{QA-ScaNN} replaces ScaNN's allocation, which by default stores each vector in a single leaf, with the greedy allocation of Algorithm~\ref{alg:greedy}. We report results from a public run of the VIBE benchmark. VIBE runs \qascann on its 8 OOD datasets, each of which comes with learning queries, and compares it with 27 other CPU methods including graph-based methods, some of which are also query-aware. \Cref{tab:vibe} summarizes the results published by VIBE~\cite{vibe26}, and \cref{app:vibe} gives \qascann's settings and the recall--QPS curves.

On llama and yi, \qascann is the fastest CPU method at recall@$100$ above $0.9$, with $1.4\times$ and $1.5\times$ the QPS of the next-fastest method. On the four datasets that use inner-product similarity, it is $2.1$--$5.0\times$ faster than LoRANN, the fastest other partition-based index, while ScaNN does not reach recall $0.9$. On the other four datasets, graph-based indexes are faster than \qascann. In VIBE's aggregate score, which divides each method's throughput at recall@$100\ge0.9$ by that of the fastest method on each dataset, \qascann averages $56.6\%$ over the 8 datasets and ranks third of 28 CPU methods, behind only the graph-based indexes \texttt{rinnd-sq} ($80.6\%$) and \texttt{pynndescent-sq} ($56.9\%$).

\begin{table}[t]
  \caption{\qascann on VIBE's 8 OOD datasets, from VIBE's published results. On each dataset, \qascann is ranked by its fastest configuration reaching recall@$100\ge0.9$. The speedup columns compare with ScaNN, the fastest other partition-based method, and the fastest other CPU method; a dash means ScaNN does not reach recall $0.9$ (maximum recall in parentheses). The last column reports index size relative to the float32 base vectors.}
  \label{tab:vibe}
  \begin{center}
    \begin{small}
      \setlength{\tabcolsep}{3pt}
      \begin{tabular}{lcrcllc}
        \toprule
        Dataset & Rank & QPS & vs.\ ScaNN & vs.\ best partition & vs.\ best other & Size \\
        \midrule
        llama & 1/12 & 16{,}895 & -- (0.56) & 4.93$\times$ (LoRANN) & 1.41$\times$ (\texttt{mlann}) & 1.6$\times$ \\
        yi & 1/12 & 11{,}059 & -- (0.69) & 4.96$\times$ (LoRANN) & 1.51$\times$ (\texttt{rinnd-sq}) & 2.1$\times$ \\
        cqadupstack-lemur & 2/15 & 296 & -- (0.65) & 2.05$\times$ (LoRANN) & 0.55$\times$ (\texttt{rinnd-sq}) & 2.9$\times$ \\
        cqadupstack-muvera & 3/14 & 262 & -- (0.88) & 2.43$\times$ (LoRANN) & 0.51$\times$ (\texttt{rinnd-sq}) & 1.8$\times$ \\
        \midrule
        hotpotqa-harrier & 8/26 & 1{,}202 & 1.94$\times$ & 1.07$\times$ (LoRANN) & 0.35$\times$ (\texttt{glass}) & 1.1$\times$ \\
        yandex & 8/28 & 4{,}353 & 1.11$\times$ & 1.11$\times$ (ScaNN) & 0.53$\times$ (\texttt{rinnd-sq}) & 1.8$\times$ \\
        imagenet-align & 5/26 & 4{,}799 & 1.28$\times$ & 0.82$\times$ (LoRANN) & 0.41$\times$ (\texttt{deg-qg}) & 1.2$\times$ \\
        laion-clip & 15/26 & 1{,}711 & 0.65$\times$ & 0.48$\times$ (LoRANN) & 0.19$\times$ (\texttt{rinnd-sq}) & 2.3$\times$ \\
        \bottomrule
      \end{tabular}
    \end{small}
  \end{center}
  \vskip -0.1in
\end{table}

\section{Discussion}\label{sec:discussion}

We introduced query-aware replication, which uses a sample of query vectors to learn which vectors to copy into which lists in a partition-based index such as IVF. We showed that choosing the best allocation is an instance of budgeted maximum coverage and gave a greedy algorithm with a worst-case approximation guarantee. On 24 datasets from VIBE, query-aware replication improves IVF's recall-latency tradeoff over query-agnostic replication and other query-aware baselines. Combined with ScaNN, it yields the fastest CPU method in VIBE on two of its out-of-distribution datasets.

We leave the question of learning the best routing function for a query distribution, possibly jointly with the allocation, for future work. Another important future direction is designing principled and practical query-aware graph-based algorithms.

\section*{Reproducibility}

Code to reproduce the experiments in this paper is available at \url{https://github.com/apadaki/qa-replication}. \qascann is available at \url{https://github.com/HNSWbeatsLSH/QA-ScaNN}, and its VIBE results~\cite{vibe26} at \url{https://vector-index-bench.github.io/tradeoff.html} (accessed December 21, 2026).

\section*{Acknowledgements}

This work was supported by the National Science Foundation (NSF) Grant No.~\mbox{CCF-2337993}; by the NSF GRFP under Grant No.~\mbox{DGE-2236662}; and in part by NSF \mbox{DBI-2400135} and \mbox{IIS-2551799}.

\section*{AI Use Statement}

AI tools were used extensively in writing the experimental code for this paper. They were also used to help with writing, typesetting, and creating diagrams. The authors take full responsibility for the content and presentation of the paper.

\bibliography{main}
\bibliographystyle{iclr2027_conference}

\newpage
\appendix

\section{Omitted Proofs}\label{app:proofs}

Our generalization bounds use the following one-sided form of Bernstein's inequality.

\begin{theorem}[Bernstein's inequality; \citealp{boucheron13}]\label{thm:bernstein}
  Let $X_1, \dots, X_s$ be independent random variables in $[0,1]$ with mean $\mu$ and variance at most $\sigma^2$. Then for every $t > 0$,
  \[
    \Pr\Big[\mu - \frac{1}{s}\sum_{i=1}^s X_i \ge t\Big] \le \exp\Big(-\frac{st^2}{2(\sigma^2 + t/3)}\Big).
  \]
  In particular, for every $L > 0$, with probability at least $1 - e^{-L}$, $\mu \le \frac{1}{s}\sum_i X_i + \sqrt{2\sigma^2L/s} + 2L/(3s)$.
\end{theorem}

Throughout, we let $f(X) = |\cov(X)|$ denote the number of demand pairs covered by a set of copies $X$.

\subsection*{Proof of \cref{thm:main}}

Let $O$ be an optimal solution of~\eqref{eq:bmc}, so $c(O) \le B'$ and $f(O) = \OPT(B')$. Consider step $i$ in the execution of Algorithm~\ref{alg:greedy}. Let $X_i$ be the current set at this step, $c_i$ the cost of the $i$-th copy, and $g_i = f(O) - f(X_i)$ the remaining gap in covered demand pairs.

Before step $i$, the copies in $O$ cover at least $g_{i-1}$ demand pairs that $X_{i-1}$ does not, at a total cost of at most $B'$. Therefore, some copy must cover at least $c_i g_{i-1}/B'$ new pairs, meaning:
\[
  g_i \ \le\ \Big(1 - \frac{c_i}{B'}\Big)\, g_{i-1} \ \le\ e^{-c_i/B'}\, g_{i-1}.
\]

The algorithm stops once $c(\bX)\ge B'$, giving $f(\bX)\ge (1-1/e)\cdot\OPT(B')$ and $c(\bX) < B'+1$.

\subsection*{Proof of \cref{thm:cost-gen}}

Let $\pi_j = \Pr_{q\sim\calD}[j \in R(q)]$. Since a query scans every entry of every list it probes,
\[
  \Cost_\calD(A) = \sum_{j=1}^m \pi_j |L_j(A)|, \qquad \Cost_Q(A) = \sum_{j=1}^m \hat\pi_j |L_j(A)|.
\]

We begin by bounding the error of a single list. $\hat\pi_j$ is an average of $s$ independent draws from Bernoulli$(\pi_j)$, whose variance is $\pi_j(1-\pi_j) \le \pi_j$, so by \cref{thm:bernstein} with $L = \ln(m/\delta)$, with probability at least $1 - \delta/m$,
\[
  \pi_j \le \hat\pi_j + \sqrt{2\pi_j L/s} + 2L/(3s).
\]

Write $a = \sqrt{2L/s}$ and $\rho = \hat\pi_j + a^2 / 3$, so that $\pi_j\le \rho + a\sqrt{\pi_j}$, implying \[\sqrt{\pi_j} \le \frac{a+\sqrt{a^2+4\rho}}{2}\le a + \sqrt{\rho}\]
Thus, \[\pi_j \le \rho + a^2+a\sqrt{\rho} \le \hat\pi_j + a\sqrt{\hat\pi_j} + (1 + 1/3 + 1/\sqrt{3})a^2 \le \hat\pi_j + \sqrt{2\hat\pi_j L / s} + 4L/s.\]

By a union bound, this holds for all $m$ lists with probability $1-\delta$. Multiplying by $|L_j(A)|$ and summing over $j$,
\[
  \Cost_\calD(A) \le\ \Cost_Q(A) + \sqrt{\frac{2L}{s}} \sum_{j=1}^m |L_j(A)| \sqrt{\hat\pi_j} + \frac{4L|A|}{s}.
\]
By Cauchy--Schwarz, $\sum_j |L_j(A)| \sqrt{\hat\pi_j} \le \sqrt{\sum_j |L_j(A)| \cdot \sum_j |L_j(A)|\,\hat\pi_j} = \sqrt{|A|\,\Cost_Q(A)}$, completing the proof.

\subsection*{Proof of \cref{thm:recall-gen}}

For a query $q$, let $f_A(q) = 1 - |F_A(q)|/k \in [0,1]$ be the fraction of its neighbors that $A$ misses, so that $1 - \Rec_\calD(A) = \E_{q\sim\calD}[f_A(q)]$ and $1 - \Rec_Q(A)$ is the average of $f_A$ over $Q$.

Fix an allocation $A \supseteq A_0$ with $b$ copies. Then $1 - \Rec_Q(A)$ is an average of $s$ independent draws of $f_A(q) \in [0,1]$ with mean $1 - \Rec_\calD(A)$, so by Hoeffding's inequality, with probability at least $1 - \delta_b$,
\[
  \Rec_\calD(A) \ge \Rec_Q(A) - \sqrt{L_b/(2s)}, \qquad L_b = \ln(1/\delta_b).
\]

We now take a union bound over all allocations. There are at most $(nm)^b$ allocations $A\supset A_0$ with $b$ copies. Setting $\delta_b = \delta / \big(2^{b+1}(nm)^b\big)$, so that $L_b = \ln(2/\delta) + b\ln(2nm)$, the total failure probability is at most \[\sum_{b=0}^\infty (nm)^b\cdot\delta/\big(2^{b+1}(nm)^b\big) = \delta.\]

\FloatBarrier
\section{Additional Experimental Details}\label{app:details}

\subsection{Datasets}\label{app:datasets}

\cref{tab:datasets} gives the size, dimensionality, metric, and number of sample queries of each of the 24 VIBE datasets.

\begin{table}[!htbp]
  \caption{The 24 VIBE datasets, by number of base vectors $n$, with $m = \lfloor \sqrt{n} \rfloor$ lists and $s$ learning queries. On ID datasets, the learning queries are a uniform $20\%$ of the base vectors, and their neighbors exclude the query itself.}
  \label{tab:datasets}
  \begin{center}
    \begin{small}
      \begin{tabular}{lrrlrrc}
        \toprule
        Dataset & $n$ & $d$ & Metric & $m$ & $s$ & Queries \\
        \midrule
        yi & 187{,}843 & 128 & ip & 433 & 186{,}843 & OOD \\
        celeba-resnet & 201{,}599 & 2048 & cosine & 448 & 40{,}320 & ID \\
        llama & 256{,}921 & 128 & ip & 506 & 255{,}921 & OOD \\
        simplewiki-openai & 260{,}372 & 3072 & normalized & 510 & 52{,}074 & ID \\
        coco-nomic & 282{,}360 & 768 & normalized & 531 & 114{,}054 & OOD \\
        cqadupstack-lemur & 457{,}149 & 2048 & ip & 676 & 1{,}331{,}947 & OOD \\
        cqadupstack-muvera & 457{,}149 & 5120 & ip & 676 & 1{,}331{,}947 & OOD \\
        ccnews-nomic & 495{,}328 & 768 & normalized & 703 & 99{,}066 & ID \\
        inaturalist-resnet & 499{,}000 & 2048 & cosine & 706 & 99{,}800 & ID \\
        yahoo-minilm & 677{,}305 & 384 & normalized & 822 & 135{,}461 & ID \\
        landmark-dino & 760{,}757 & 768 & cosine & 872 & 152{,}151 & ID \\
        landmark-nomic & 760{,}757 & 768 & normalized & 872 & 152{,}151 & ID \\
        agnews-mxbai & 769{,}382 & 1024 & euclidean & 877 & 153{,}876 & ID \\
        yandex & 1{,}000{,}000 & 200 & cosine & 1{,}000 & 1{,}000{,}000 & OOD \\
        laion-clip & 1{,}000{,}448 & 512 & normalized & 1{,}000 & 999{,}448 & OOD \\
        glove & 1{,}192{,}514 & 200 & cosine & 1{,}092 & 238{,}503 & ID \\
        imagenet-align & 1{,}281{,}167 & 640 & normalized & 1{,}131 & 315{,}648 & OOD \\
        imagenet-clip & 1{,}281{,}167 & 512 & normalized & 1{,}131 & 256{,}233 & ID \\
        arxiv-nomic & 1{,}344{,}643 & 768 & normalized & 1{,}159 & 268{,}929 & ID \\
        codesearchnet-jina & 1{,}374{,}067 & 768 & cosine & 1{,}172 & 274{,}813 & ID \\
        gooaq-distilroberta & 1{,}475{,}024 & 768 & normalized & 1{,}214 & 295{,}005 & ID \\
        hotpotqa-harrier & 5{,}233{,}329 & 640 & normalized & 2{,}287 & 96{,}845 & OOD \\
        msmarco-qwen & 8{,}840{,}823 & 1024 & normalized & 2{,}973 & 1{,}768{,}165 & ID \\
        dpr-jina & 20{,}969{,}760 & 768 & normalized & 4{,}579 & 4{,}193{,}952 & ID \\
        \bottomrule
      \end{tabular}
    \end{small}
  \end{center}
\end{table}

\subsection{IVF and Baselines}\label{app:baselines}

All methods share one set of IVF centroids, computed by Faiss $k$-means~\cite{douze26} with 20 iterations and a fixed seed (Faiss trains on a random sample of $256m$ base vectors).

For RAIRS~\cite{yang26}, we use only its redundant assignment rule (AIR) and not its list layout optimization (which avoids recomputing distances to a vector stored in several probed lists). AIR scores each of a vector's 10 nearest lists by $\|\gamma'\|^2 + \lambda\langle \gamma, \gamma'\rangle$ with $\lambda = 0.5$ and adds a copy to the best list other than the home list. The home list scores $(1+\lambda)\|\gamma\|^2$, and under the default rule, a vector whose home list scores lowest gets no copy, while our strict variant always adds one; we run both settings (\cref{sec:exp-setup}).

\subsection{\texorpdfstring{\qaivf}{QA-IVF}}\label{app:qa-settings}

Because the greedy's allocations are nested, we compute an allocation at every index size in a single run. We evaluate it from $1$ to $3$ entries per vector in steps of $0.02$, then in steps of $0.1$ up to $5$, $0.25$ up to $10$, $0.5$ up to $20$, $1$ up to $100$, and $10$ beyond, until every demand pair is covered.

\subsection{Latency Measurement}\label{app:latency}

The latency measurements in the paper are obtained with the following protocol.

\paragraph{Index and search.} Each configuration is loaded into a Faiss 1.15 \texttt{IndexIVFFlat} holding the allocation's entries. We patched Faiss with an option, \texttt{skip\_duplicate\_ids}, that removes repeated ids from a query's results; every stored copy is still scanned and scored. Searches use $\texttt{nprobe} = \ell$ and $k = 100$, and the timings include ranking the $m$ centroids.

\paragraph{Rounds.} We run 10 rounds of timing. Each round visits every configuration of a dataset once, in random order; for each, it runs 50 untimed warm-up searches and then times all 1000 test queries, one query per call. A configuration's latency is the median over rounds of its mean time per query.

\paragraph{Hardware details.} All experiments were run on an AMD EPYC 9575F machine ($2 \times 64$ cores) with 3~TB of RAM. Builds used 32 threads and searches were single-threaded.

\subsection{Build Time}\label{app:build}

Here, we present the build time of \qaivf and the other baselines in \cref{sec:experiments}.

\begin{table}[!htbp]
  \caption{Build time in seconds of each method's configuration scanning the fewest candidates per query at recall@100 $\geq 0.9$ and index size $\leq 3\times$, over the 24 datasets (32 threads). Nearest neighbors of the learning queries are precomputed and not included in build time (see footnote~\ref{fn:knn}).}
  \label{tab:build}
  \begin{center}
    \begin{small}
      \begin{tabular}{lcc}
        \toprule
        Method & Median & Max \\
        \midrule
        Vanilla IVF & 10 & 687 \\
        top-$r$ & 11 & 485 \\
        $\eps$-closure & 11 & 544 \\
        SPANN & 10 & 539 \\
        RAIRS & 11 & 624 \\
        SOAR & 14 & 2519 \\
        \qaivf & 21 & 704 \\
        \bottomrule
      \end{tabular}
    \end{small}
  \end{center}
\end{table}

\FloatBarrier
\section{Full Experimental Results}\label{app:full}

\subsection{Full Recall vs. Cost Curves}\label{app:full-curves}

\begin{figure}[!htbp]
  \centering
  \includegraphics[width=\textwidth]{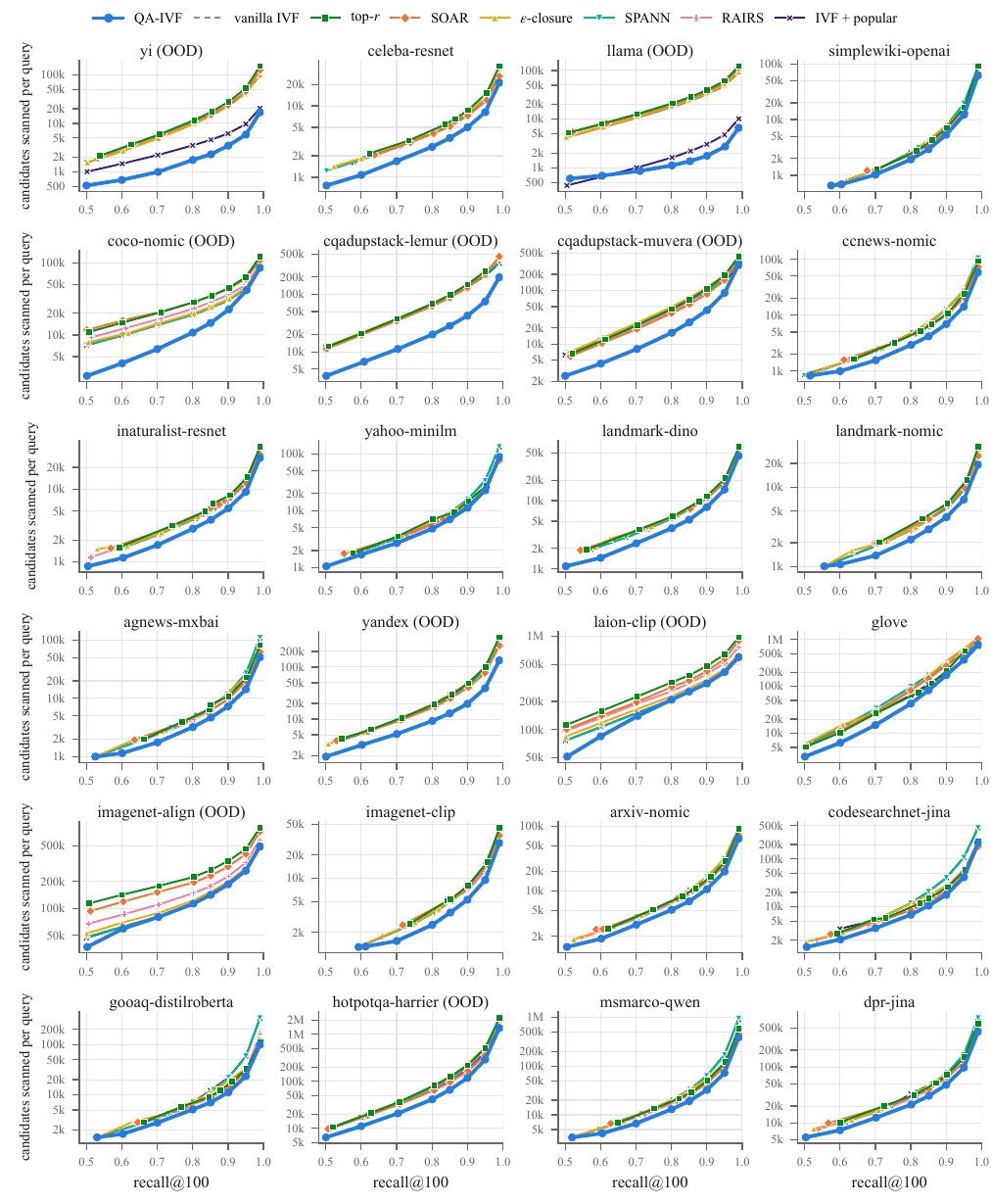}
  \caption{Recall@100 against candidates scanned per query with no cap on index size, for all 24 datasets, as in \cref{fig:recall-cand}.}
  \label{fig:recall-cand-all}
\end{figure}

\Cref{fig:recall-cand-all} shows recall@100 against candidates scanned for all 24 datasets with no cap on index size, and \cref{tab:nocap} gives the ratio of the best baseline's candidates to \qaivf's at recall $0.9$, $0.95$, and $0.99$.

\begin{table}[!htbp]
  \caption{Number of candidates scanned by the baseline (any query-agnostic method or IVF + popular) that scans the fewest divided by those of \qaivf, with no cap on index size, at each recall@100 target. Entries $1.5\times$ or more are bolded.}
  \label{tab:nocap}
  \begin{center}
    \begin{small}
      \setlength{\tabcolsep}{4pt}
      \begin{tabular}{lccc}
        \toprule
        Dataset & $0.9$ & $0.95$ & $0.99$ \\
        \midrule
        \multicolumn{4}{l}{\textit{In-distribution queries}} \\
        celeba-resnet & 1.45 & 1.45 & 1.23 \\
        simplewiki-openai & 1.14 & 1.09 & 0.95 \\
        ccnews-nomic & 1.42 & 1.46 & 1.25 \\
        inaturalist-resnet & 1.28 & 1.33 & 1.12 \\
        yahoo-minilm & 1.08 & 1.06 & 0.87 \\
        landmark-dino & 1.38 & 1.27 & 1.04 \\
        landmark-nomic & 1.30 & 1.34 & 1.29 \\
        agnews-mxbai & 1.36 & 1.37 & 1.23 \\
        glove & 1.12 & 0.96 & 0.91 \\
        imagenet-clip & 1.34 & 1.31 & 1.25 \\
        arxiv-nomic & 1.41 & 1.26 & 1.12 \\
        codesearchnet-jina & 1.16 & 1.05 & 0.83 \\
        gooaq-distilroberta & 1.30 & 1.23 & 1.13 \\
        msmarco-qwen & 1.41 & 1.35 & 1.18 \\
        dpr-jina & 1.40 & 1.28 & 1.08 \\
        \midrule
        \multicolumn{4}{l}{\textit{Out-of-distribution queries}} \\
        yi & \textbf{1.78} & \textbf{1.65} & 1.21 \\
        llama & \textbf{1.72} & \textbf{1.74} & \textbf{1.53} \\
        coco-nomic & 1.33 & 1.04 & 0.99 \\
        cqadupstack-lemur & \textbf{3.08} & \textbf{2.79} & \textbf{1.75} \\
        cqadupstack-muvera & \textbf{2.01} & \textbf{1.67} & 0.91 \\
        yandex & \textbf{2.06} & \textbf{1.97} & \textbf{1.93} \\
        laion-clip & 1.00 & 0.99 & 0.99 \\
        imagenet-align & 0.97 & 0.99 & 0.97 \\
        hotpotqa-harrier & 1.40 & 1.24 & 1.03 \\
        \midrule
        Median, all 24 & 1.37 & 1.29 & 1.12 \\
        \bottomrule
      \end{tabular}
    \end{small}
  \end{center}
\end{table}

\subsection{Full Index Size vs. Cost Results}\label{app:full-size}

\begin{figure}[!htbp]
  \centering
  \includegraphics[width=\textwidth]{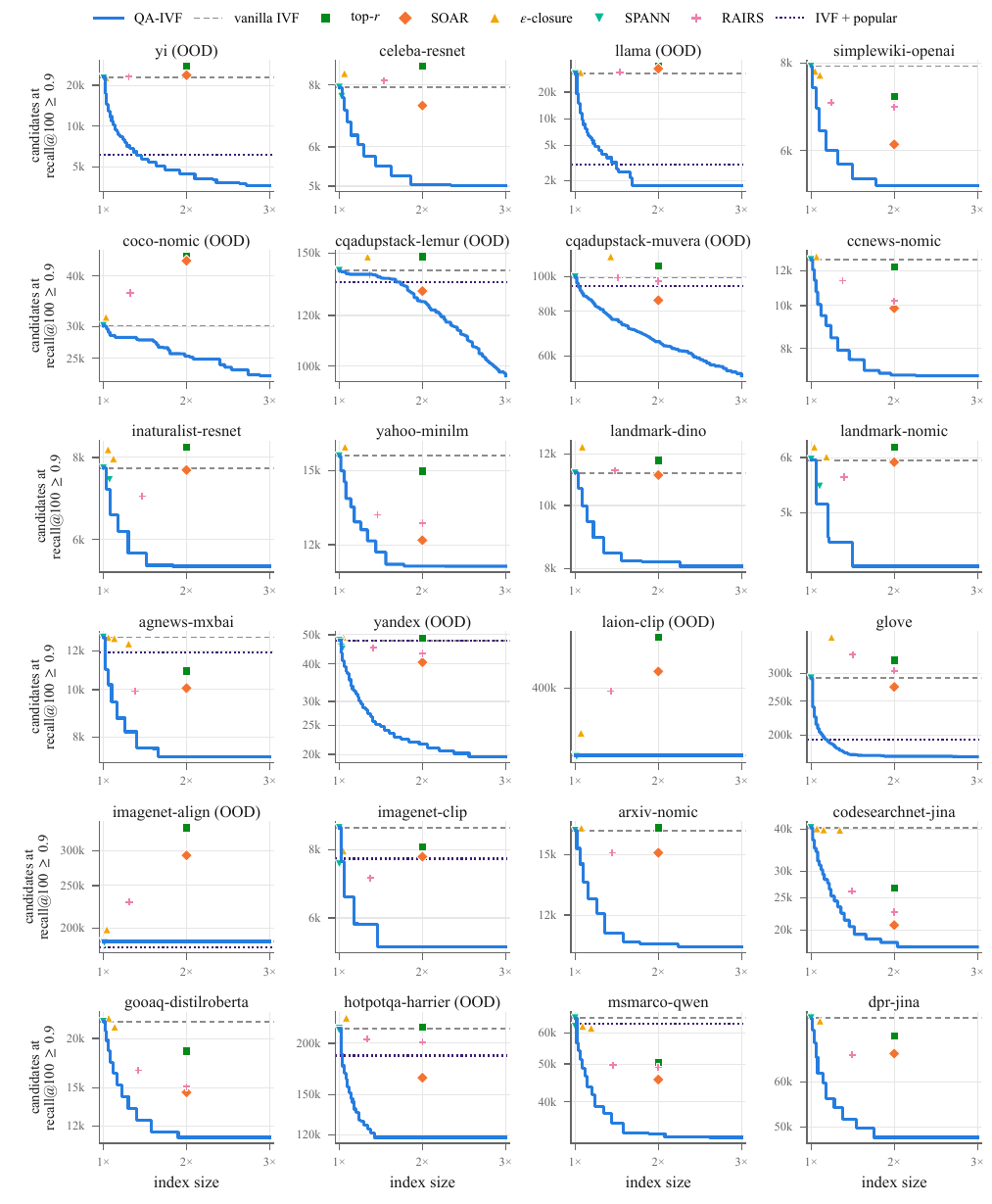}
  \caption{Index size against candidates scanned per query at recall@100 $\geq 0.9$, for all 24 datasets. \qaivf (line): best configuration under each size cap. Baselines (markers): each method's Pareto-optimal settings of size $\leq 3\times$. Dashed: vanilla IVF. Dotted: IVF + popular, whenever its popular set is non-empty.}
  \label{fig:size-cost-all}
\end{figure}

\Cref{fig:size-cost-all} extends the top row of \cref{fig:size-cost} to all 24 datasets. \Cref{tab:qps-all} gives the QPS of each method, and \cref{tab:speedup-cand} gives the per-dataset candidate reductions corresponding to \cref{tab:speedup-qps}.

\begin{table}[!htbp]
  \caption{Queries per second at recall@100 $\geq 0.9$: vanilla IVF, the fastest baseline with index size $\leq 3\times$ (in parentheses), and \qaivf under size caps of $1.5\times$, $2\times$, and $3\times$. $^\star$: OOD. Pop.: IVF + popular.}
  \label{tab:qps-all}
  \begin{center}
    \begin{small}
      \setlength{\tabcolsep}{3pt}
      \begin{tabular}{lrlrrr}
        \toprule
        Dataset & IVF & Best baseline & QA $1.5\times$ & QA $2\times$ & QA $3\times$ \\
        \midrule
        yi$^\star$ & 2{,}549 & 9{,}978 (Pop.) & 9{,}124 & 11{,}696 & 13{,}459 \\
        celeba-resnet & 571 & 622 (SOAR) & 802 & 859 & 898 \\
        llama$^\star$ & 1{,}816 & 16{,}461 (Pop.) & 15{,}773 & 20{,}877 & 20{,}877 \\
        simplewiki-openai & 355 & 453 (SOAR) & 502 & 521 & 521 \\
        coco-nomic$^\star$ & 316 & 316 (IVF) & 321 & 382 & 416 \\
        cqadupstack-lemur$^\star$ & 34 & 36 (SOAR) & 35 & 39 & 51 \\
        cqadupstack-muvera$^\star$ & 19 & 21 (SOAR) & 24 & 27 & 33 \\
        ccnews-nomic & 925 & 1{,}165 (SOAR) & 1{,}498 & 1{,}645 & 1{,}611 \\
        inaturalist-resnet & 570 & 619 (RAIRS) & 737 & 751 & 751 \\
        yahoo-minilm & 1{,}401 & 1{,}806 (SOAR) & 1{,}851 & 1{,}947 & 1{,}965 \\
        landmark-dino & 1{,}001 & 1{,}024 (SOAR) & 1{,}350 & 1{,}361 & 1{,}400 \\
        landmark-nomic & 1{,}775 & 1{,}909 (SPANN) & 2{,}407 & 2{,}407 & 2{,}407 \\
        agnews-mxbai & 566 & 740 (RAIRS) & 927 & 958 & 958 \\
        yandex$^\star$ & 823 & 1{,}005 (SOAR) & 1{,}612 & 1{,}824 & 2{,}017 \\
        laion-clip$^\star$ & 55 & 55 (IVF) & 56 & 56 & 56 \\
        glove & 140 & 212 (Pop.) & 238 & 241 & 241 \\
        imagenet-align$^\star$ & 77 & 79 (Pop.) & 79 & 79 & 79 \\
        imagenet-clip & 1{,}620 & 1{,}954 (RAIRS) & 2{,}548 & 2{,}548 & 2{,}548 \\
        arxiv-nomic & 513 & 567 (RAIRS) & 724 & 719 & 732 \\
        codesearchnet-jina & 284 & 548 (SOAR) & 564 & 621 & 642 \\
        gooaq-distilroberta & 442 & 656 (SOAR) & 726 & 833 & 833 \\
        hotpotqa-harrier$^\star$ & 66 & 85 (SOAR) & 118 & 118 & 118 \\
        msmarco-qwen & 144 & 201 (SOAR) & 259 & 268 & 277 \\
        dpr-jina & 150 & 175 (RAIRS) & 218 & 238 & 238 \\
        \bottomrule
      \end{tabular}
    \end{small}
  \end{center}
\end{table}

\begin{table}[!htbp]
  \caption{Candidate reduction of \qaivf, limited to the index size shown, over the baseline that scans the fewest candidates with size $\leq 3\times$ (column ``Baseline''), at recall@100 $\geq 0.9$. Pop.: IVF + popular. Bold: $1.5\times$ or more.}
  \label{tab:speedup-cand}
  \begin{center}
    \begin{small}
      \setlength{\tabcolsep}{3pt}
      \begin{tabular}[t]{llcccc}
        \toprule
        \multicolumn{2}{l}{\textit{In-distribution queries}} & \multicolumn{4}{c}{\qaivf, index size} \\
        \cmidrule(lr){3-6}
        Dataset & Baseline & $\leq 1.5\times$ & $\leq 2\times$ & $\leq 2.5\times$ & $\leq 3\times$ \\
        \midrule
        celeba-resnet & SOAR & 1.33 & 1.45 & 1.45 & 1.45 \\
        simplewiki-openai & SOAR & 1.12 & 1.14 & 1.14 & 1.14 \\
        ccnews-nomic & SOAR & 1.31 & 1.42 & 1.42 & 1.42 \\
        inaturalist-resnet & RAIRS & 1.22 & 1.28 & 1.28 & 1.28 \\
        yahoo-minilm & SOAR & 1.04 & 1.08 & 1.08 & 1.08 \\
        landmark-dino & SOAR & 1.32 & 1.36 & 1.38 & 1.38 \\
        landmark-nomic & SPANN & 1.30 & 1.30 & 1.30 & 1.30 \\
        agnews-mxbai & RAIRS & 1.30 & 1.36 & 1.36 & 1.36 \\
        glove & Pop. & 1.10 & 1.11 & 1.11 & 1.12 \\
        imagenet-clip & RAIRS & 1.34 & 1.34 & 1.34 & 1.34 \\
        arxiv-nomic & SOAR & 1.34 & 1.40 & 1.41 & 1.41 \\
        codesearchnet-jina & SOAR & 1.01 & 1.13 & 1.16 & 1.16 \\
        gooaq-distilroberta & SOAR & 1.18 & 1.30 & 1.30 & 1.30 \\
        msmarco-qwen & SOAR & 1.29 & 1.38 & 1.40 & 1.41 \\
        dpr-jina & RAIRS & 1.30 & 1.40 & 1.40 & 1.40 \\
        \bottomrule
      \end{tabular}\hspace{1em}%
      \begin{tabular}[t]{llcccc}
        \toprule
        \multicolumn{2}{l}{\textit{Out-of-distribution queries}} & \multicolumn{4}{c}{\qaivf, index size} \\
        \cmidrule(lr){3-6}
        Dataset & Baseline & $\leq 1.5\times$ & $\leq 2\times$ & $\leq 2.5\times$ & $\leq 3\times$ \\
        \midrule
        yi & Pop. & 1.08 & 1.39 & \textbf{1.60} & \textbf{1.69} \\
        llama & Pop. & 1.13 & \textbf{1.72} & \textbf{1.72} & \textbf{1.72} \\
        coco-nomic & IVF & 1.08 & 1.19 & 1.27 & 1.33 \\
        cqadupstack-lemur & SOAR & 0.95 & 1.04 & 1.17 & 1.36 \\
        cqadupstack-muvera & SOAR & 1.13 & 1.30 & 1.47 & \textbf{1.63} \\
        yandex & SOAR & \textbf{1.63} & \textbf{1.87} & \textbf{2.01} & \textbf{2.06} \\
        laion-clip & SPANN & 1.00 & 1.00 & 1.00 & 1.00 \\
        imagenet-align & Pop. & 0.97 & 0.97 & 0.97 & 0.97 \\
        hotpotqa-harrier & SOAR & 1.40 & 1.40 & 1.40 & 1.40 \\
        \midrule
        Median, all 24 & & 1.20 & 1.32 & 1.35 & 1.36 \\
        \bottomrule
      \end{tabular}
    \end{small}
  \end{center}
  \vskip -0.1in
\end{table}

\subsection{Popularity Baseline}\label{app:popular}

To test whether \qaivf's gains come only from a few vectors that many queries retrieve, we compare it with two baselines that use the same learning queries. Both rank base vectors by their \emph{popularity}: the number of learning queries that have the vector among their 100 nearest neighbors.

The \emph{popularity} baseline stores the $R$ most popular vectors in one list, and every query scans only that list. \emph{IVF + popular} moves the $R$ most popular vectors from their home lists into a shared list, which every query scans in addition to its $\ell$ nearest lists. Setting $R = 0$ gives vanilla IVF, and setting $\ell = 0$ gives the popularity baseline.

\begin{figure}[!htbp]
  \centering
  \includegraphics[width=\textwidth]{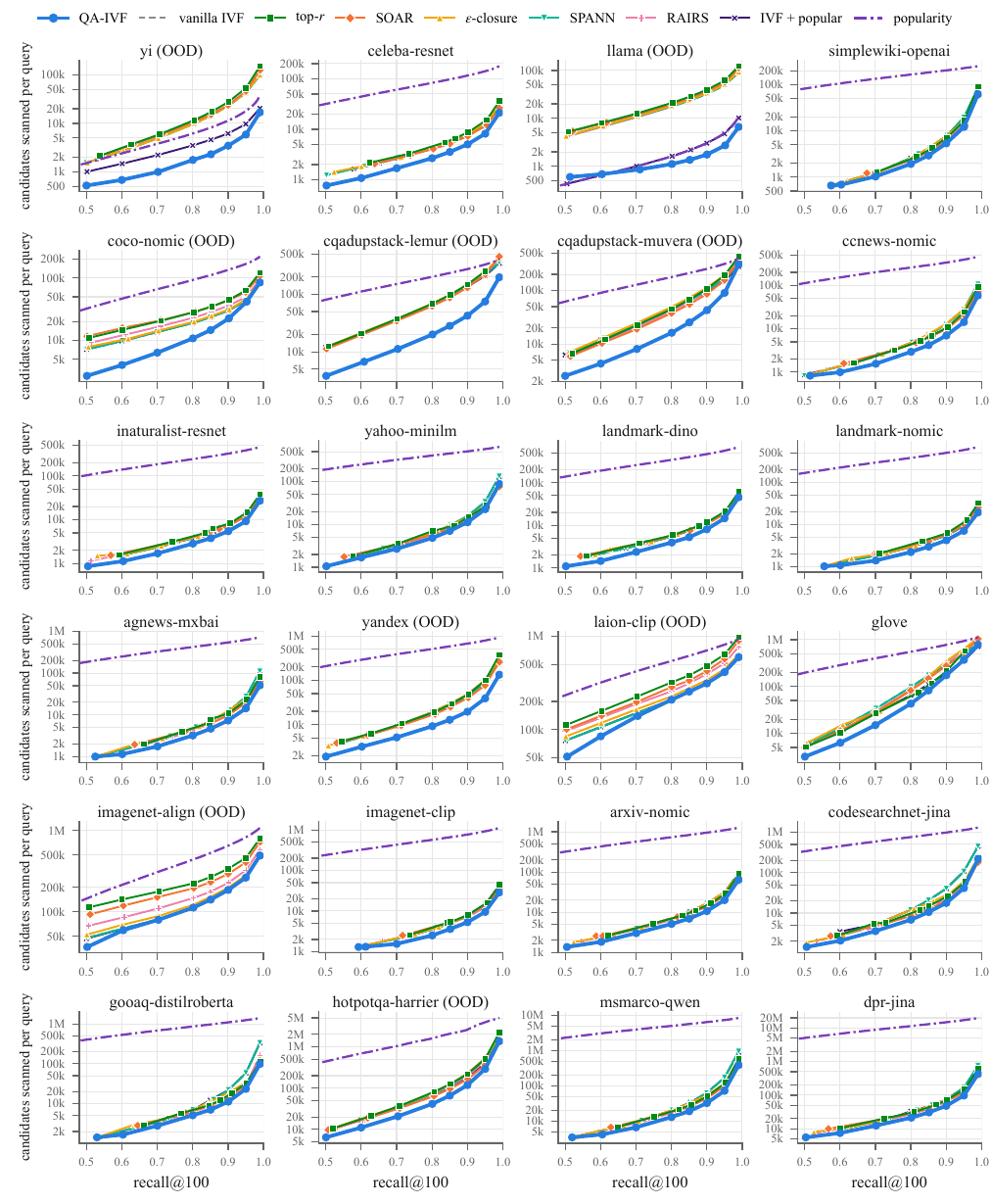}
  \caption{Recall@100 against candidates scanned per query with no cap on index size, for all 24 datasets, as in \cref{fig:recall-cand-all}, together with the popularity baseline, which scans the $R$ base vectors most often among the learning queries' 100 nearest neighbors.}
  \label{fig:popular}
\end{figure}

For IVF + popular, we also try a version of popularity that counts only the (query, neighbor) pairs that IVF misses, i.e., where the query does not probe the neighbor's home list at $\ell_{\text{train}} \in {1, 2, 4}$. These are the pairs that \qaivf covers with copies. We sweep $R$ over $0$ and $400$ log-spaced values from $10$ to $n$, and $\ell$ from $0$ to $m$, and report the cheapest configuration over the four versions of popularity. \Cref{fig:popular} shows the results on all 24 datasets.

At recall $0.9$, the popularity baseline scans $10.6\times$ and $2.0\times$ fewer candidates than the best query-agnostic method on llama and yi, but more than vanilla IVF on the other 22 datasets. IVF + popular scans $10.7\times$, $3.7\times$, and $1.5\times$ fewer candidates than vanilla IVF on llama, yi, and glove, and $1.01$--$1.16\times$ fewer on 8 other datasets, where it always does best with the missed-pairs version. On the remaining 13 datasets, its best configuration has no popular vectors. \qaivf with index size $\leq 2\times$ scans fewer candidates than IVF + popular on 23 of the 24 datasets, by a median of $1.46\times$. The one exception is imagenet-align, where it scans $3\%$ more.

\FloatBarrier
\section{Choosing Centroids from the Query Distribution}\label{app:centroids}

In \Cref{tab:centroids}, we measure the performance of \qaivf if centroids are computed via $k$-means on the learning queries; base vectors are still assigned to their nearest centroid, and all methods share the centroids. With each method taking its better choice of centroids (column Fair), \qaivf's lead over the best baseline grows from $(1.33\times, 0.99\times, 1.00\times)$ to $(4.7\times, 4.9\times, 2.1\times)$ on coco, imagenet-align, and laion, respectively. With centroids fit on held-out queries, the corresponding leads are $6.3\times$, $4.9\times$, and $1.3\times$. On the other six OOD datasets, every method is slower with learning-set centroids.

\begin{table}[!htbp]
  \caption{Candidates scanned per query at recall@100 $\geq 0.9$ and index size $\leq 3\times$ on the 9 OOD datasets, for three choices of IVF centroids: $k$-means on the base vectors, on the learning queries, or on a held-out $10$--$50\%$ of the learning queries, in which case the greedy allocation uses the remaining queries. For each choice, Best is the query-agnostic method that scans the fewest candidates, and QA is \qaivf. The ratio columns divide Best by QA. Base compares the two with base-vector centroids. Fair lets each method use whichever of base or learning-set centroids works better for it, and Fair HO does the same with held-out centroids.}
  \label{tab:centroids}
  \begin{center}
    \begin{small}
      \setlength{\tabcolsep}{4pt}
      \begin{tabular}{l rr rr rr rrr}
        \toprule
        & \multicolumn{2}{c}{Base} & \multicolumn{2}{c}{Learning-set} & \multicolumn{2}{c}{Held-out} & \multicolumn{3}{c}{Ratio} \\
        \cmidrule(lr){2-3} \cmidrule(lr){4-5} \cmidrule(lr){6-7} \cmidrule(lr){8-10}
        Dataset & Best & QA & Best & QA & Best & QA & Base & Fair & Fair HO \\
        \midrule
        yi & 22.7k & 3.64k & 159k & 7.6k & 159k & 6.71k & 6.23$\times$ & 6.23$\times$ & 6.23$\times$ \\
        llama & 32.2k & 1.76k & 246k & 2.31k & 233k & 2.39k & 18.28$\times$ & 18.28$\times$ & 18.28$\times$ \\
        coco-nomic & 30.1k & 22.6k & 114k & 6.44k & 65.1k & 4.8k & 1.33$\times$ & 4.68$\times$ & 6.28$\times$ \\
        cqadupstack-lemur & 131k & 96.6k & 318k & 181k & 330k & 195k & 1.36$\times$ & 1.36$\times$ & 1.36$\times$ \\
        cqadupstack-muvera & 85.9k & 52.8k & 233k & 204k & 257k & 184k & 1.63$\times$ & 1.63$\times$ & 1.63$\times$ \\
        yandex & 40.5k & 19.7k & 65.3k & 30.8k & 70.8k & 34.6k & 2.06$\times$ & 2.06$\times$ & 2.06$\times$ \\
        laion-clip & 311k & 313k & 857k & 146k & 877k & 246k & 1.00$\times$ & 2.14$\times$ & 1.27$\times$ \\
        imagenet-align & 185k & 186k & 27.9k & 5.75k & 37.9k & 7.78k & 0.99$\times$ & 4.85$\times$ & 4.87$\times$ \\
        hotpotqa-harrier & 165k & 118k & 238k & 149k & 253k & 203k & 1.40$\times$ & 1.40$\times$ & 1.40$\times$ \\
        \bottomrule
      \end{tabular}
    \end{small}
  \end{center}
\end{table}

\FloatBarrier
\section{Comparison with LIRA}\label{app:lira}

In this appendix, we compare QA-IVF against LIRA~\cite{zeng25}, which learns both the routing function and replica placement. Its \emph{router} is a neural network that takes a query and its distances to the $m$ centroids and predicts, for each list, the probability that the list contains at least one of the query's $k$ nearest neighbors; at query time, it probes all lists whose predicted probability exceeds a threshold $\sigma$. To decide which vectors to replicate, LIRA applies the trained router to the base vectors themselves: vectors with the largest number of lists exceeding the threshold are replicated into their highest-probability alternate list.

Since query-aware replication works with any routing function, we combine it with LIRA's router. Specifically, we compare LIRA (its router and replication), LIRA's router with query-aware replication, and \qaivf. We implement LIRA's router as a two-branch MLP as in its code\footnote{See \url{https://github.com/SimoneZeng/LIRA-ANN-search}.} and train it on the learning queries $Q$. Queries probe either the lists above LIRA's threshold or the $\ell$ most probable lists, whichever is cheaper, and each method takes its cheapest configuration with index size $\leq 1.5\times$. We measure the number of candidates scanned, which is favorable to LIRA since it doesn't include the overhead of the router.

\begin{figure*}[!htbp]
  \centering
  \includegraphics[width=\textwidth]{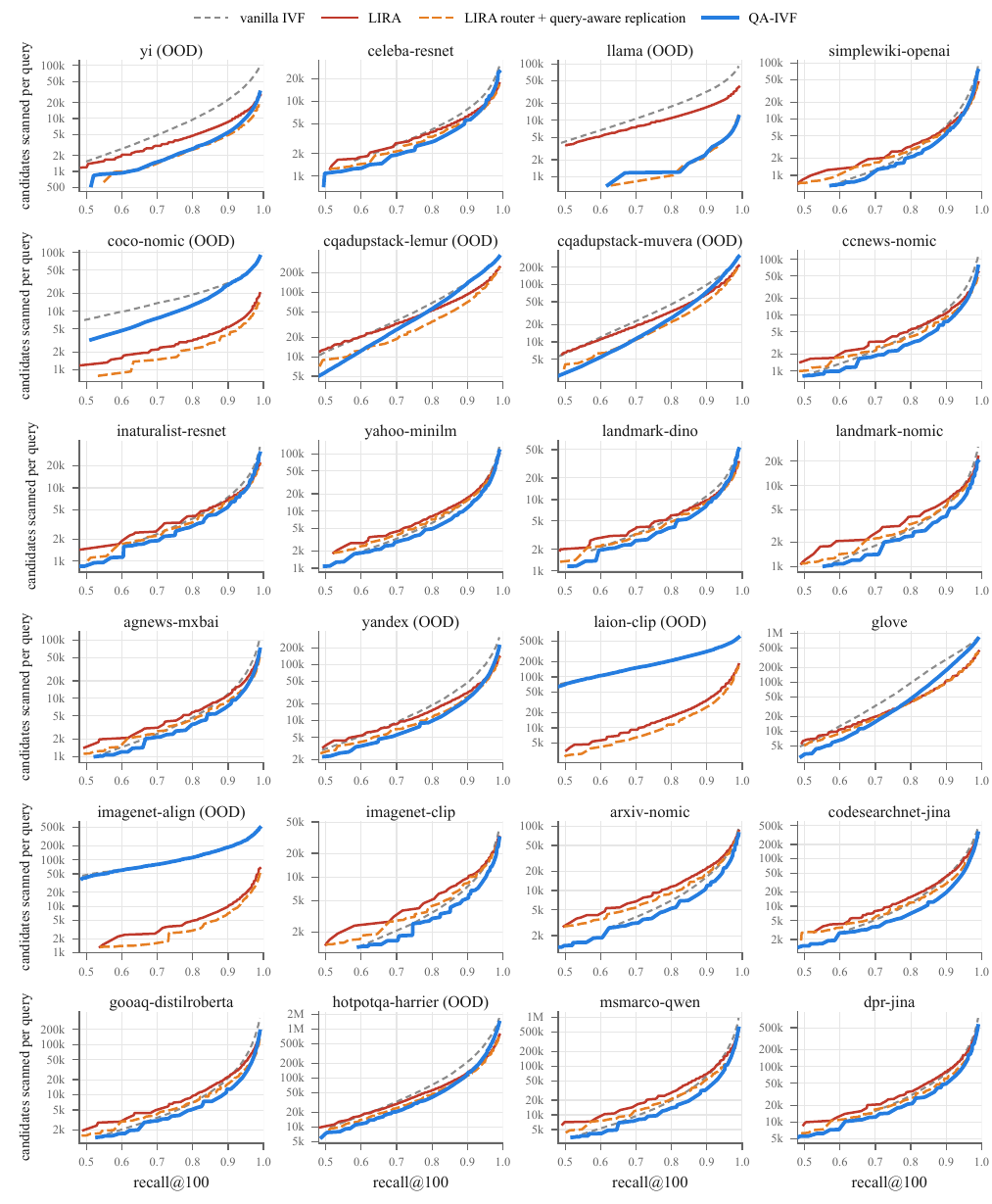}
  \caption{Recall@100 against candidates scanned per query for LIRA, LIRA's router with query-aware replication, \qaivf, and vanilla IVF, with index size $\leq 1.5\times$. The router's cost is not counted.}
  \label{fig:lira}
\end{figure*}

At recall $0.9$, LIRA's router with query-aware replication scans fewer candidates than LIRA on all 24 datasets, by a median of $1.23\times$ and up to $5.5\times$ on llama (\cref{fig:lira}). LIRA's router helps most on coco, imagenet-align, and laion; on 18 of the 24 datasets, \qaivf with centroid routing scans fewer candidates than LIRA.\par

\section{Certified Approximation of Greedy}\label{app:lp}

For the 22 datasets where \qaivf adds copies, we take its configuration from \cref{sec:exp-main} (fewest candidates at recall $0.9$, under index size $\leq 3\times$), rebuild the instance of budgeted maximum coverage, and solve the LP relaxation of~\eqref{eq:bmc} at budget equal to the greedy algorithm's cost. The optimum value of this LP upper-bounds the number of demand pairs that any allocation of that cost can cover.

\begin{figure}[!htbp]
  \centering
  \includegraphics[width=\textwidth]{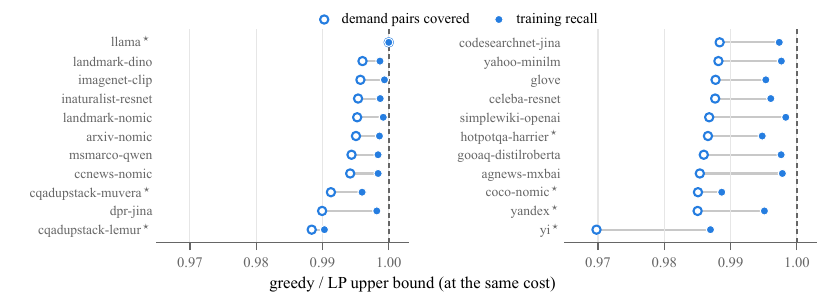}
  \caption{The greedy algorithm against the LP upper bound at the same cost, for \qaivf's configuration at recall@100 $\geq 0.9$ and index size $\leq 3\times$. Hollow circles denote the ratio of demand pairs covered, and filled circles denote the ratio of training recall, which also includes the pairs covered by the base allocation. laion and imagenet-align add no copies and are omitted. $^\star$ indicates out-of-distribution datasets.}
  \label{fig:lp}
\end{figure}

Only the budget constraint couples different vectors, so we solve the LP via Lagrangian decomposition. This splits the LP into a small LP per vector, which we solve with the HiGHS dual simplex solver, computing an upper bound by weak duality and a lower bound from a feasible primal solution, until the two agree to within a relative gap of $10^{-9}$. As \cref{fig:lp} shows, the greedy covers at least $97.0\%$ as many demand pairs as the LP (median $98.8\%$, minimum on yi) and reaches at least $98.7\%$ of the LP's training recall (median $99.8\%$, minimum also on yi).\par

\section{QA-ScaNN on VIBE}\label{app:vibe}

\paragraph{ScaNN.} ScaNN~\cite{guo20} partitions the base vectors into leaves with $k$-means, and a query searches the leaves with the closest centroids. Within each leaf, each vector's residual from the centroid is quantized via PQ ($4$ bits per block of dimensions), optionally with ScaNN's anisotropic loss. The query scores these codes with lookup tables and reranks the top candidates with exact distances.

\begin{figure*}[!htbp]
  \centering
  \includegraphics[width=\textwidth]{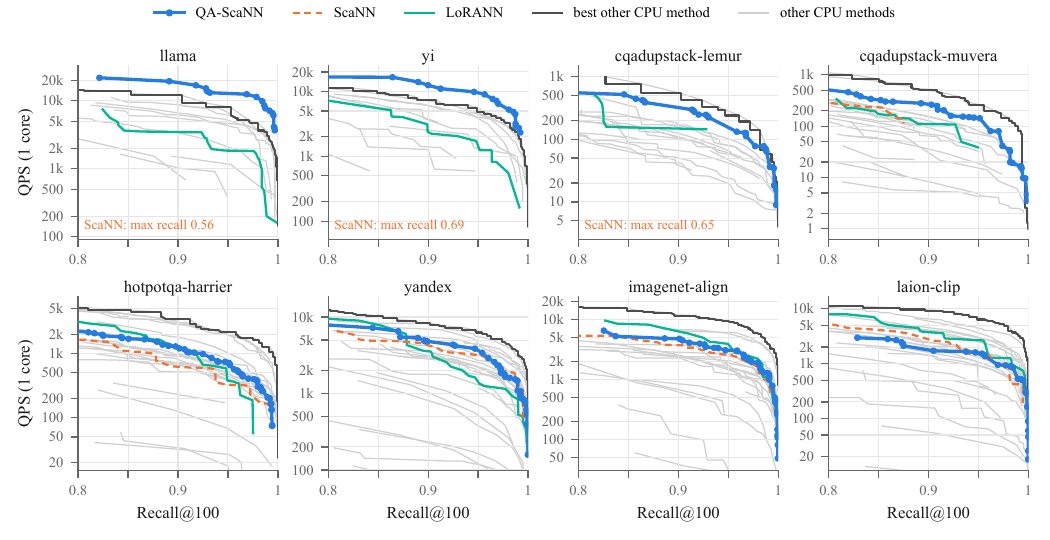}
  \caption{Recall@100 against QPS on VIBE's 8 OOD datasets, from the results published by VIBE. Each line is a CPU method's Pareto frontier. The dark gray line is the fastest CPU method other than \qascann, at each recall.}
  \label{fig:vibe}
\end{figure*}

\paragraph{\qascann.} \qascann patches ScaNN so that a vector can be stored in multiple leaves. It fits the $k$-means partition on the base vectors and runs Algorithm~\ref{alg:greedy} until the training recall@100 reaches $0.95$ or the index holds $25$ entries per vector on average. \Cref{tab:vibe-params} lists the settings that VIBE runs for \qascann, and \cref{fig:vibe} shows each method's recall--QPS frontier.

\begin{table}[!htbp]
  \caption{Parameter settings of \qascann in VIBE. VIBE builds an index for each combination of the build settings and searches it with each combination of the search settings.}
  \label{tab:vibe-params}
  \begin{center}
    \begin{small}
      \begin{tabular}{@{}ll@{}}
        \toprule
        Parameter & Values \\
        \midrule
        \multicolumn{2}{@{}l}{\textit{Build}} \\
        Leaves & $\lfloor\sqrt{n}\rfloor$ \\
        Training probes $\ell_{\text{train}}$ & $1$, $2$, $4$ \\
        Dimensions per block & $1$, $2$, $4$ \\
        Anisotropic threshold & none, $0.1$ \\
        \midrule
        \multicolumn{2}{@{}l}{\textit{Search}} \\
        Leaves searched & powers of $2$ from $\ell_{\text{train}}$ to $128$ \\
        Candidates reranked & $100$, $200$, $300$, $400$, $600$, $800$, $1000$ \\
        \bottomrule
      \end{tabular}
    \end{small}
  \end{center}
\end{table}

\end{document}